# Thermodynamics of acrylic ester mixtures

Juan Antonio González*, Fernando Hevia, Luis Felipe Sanz, Daniel Lozano-Martín, Susana Villa, João Victor Alves-Laurentino

GETEF. Departamento de Física Aplicada. Facultad de Ciencias. Universidad de Valladolid. Paseo de Belén, 7, 47011 Valladolid, Spain.

* Corresponding author, e-mail: jagl@uva.es

## Abstract

Acrylic ester + alkane or + 1-alkanol systems have been studied using a data base containing vapor-liquid equilibria, and excess molar functions: enthalpies ($H_{\mathrm{m}}^{\mathrm{E}}$), volumes ($V_{\mathrm{m}}^{\mathrm{E}}$), isobaric heat capacities ($C_{p\mathrm{m}}^{\mathrm{E}}$), and isochoric internal energies ($U_{V\mathrm{m}}^{\mathrm{E}}$). Different models have been also applied: DISQUAC, Flory, the formalism of the Kirkwood-Buff integrals and UNIFAC (Dortmund). According to the experimental data and results from the Flory model, mixtures with alkanes show weak orientational effects, while such effects are much stronger in 1-alkanol systems. In mixtures with a given *n*-alkane, interactions between ester molecules become weaker when their size increases due to the weakening of the dipolar interactions. The comparison of thermodynamic data for the mixtures methyl acrylate or methyl propanoate + heptane reveals that interactions between acrylate molecules are stronger. Results from the Kirkwood-Buff integrals suggest the existence of larger aggregates of the acrylate. Thermodynamic data for methyl methacrylate or methyl butanoate + heptane systems reveal that no meaningful difference exists between the steric effects exerted on the COO group in both esters. The $U_{V\mathrm{m}}^{\mathrm{E}}$ values for methyl methacrylate + *n*-alkane mixtures indicate that the ester may form cyclic aggregates. Acrylates are good breakers of the alcohol network and alkanol-ester interactions are practically independent of the alcohol. The different $H_{\mathrm{m}}^{\mathrm{E}}$ values for this type of solutions can be attributed to increased steric effects of the OH group in longer 1-alkanols. DISQUAC provides better $H_{\mathrm{m}}^{\mathrm{E}}$ results than UNIFAC for systems including shorter *n*-alkanes and methyl or ethyl acrylate. Both models give similar results for mixtures with 1-alkanols, although DISQUAC describes more accurately the $C_{p\mathrm{m}}^{\mathrm{E}}$ curves of these solutions.

**Keywords**: acrylates; alkanes; 1-alkanols; orientational effects; models.

# 1. Introduction

Acrylic esters are an important class of compounds due to their many applications [1]. They are used in paints, textiles [1], oil industry [2,3], adhesives [4] or in modifying cements [5]. They are also used in the synthesis of various pharmaceutical intermediates or dentistry [6]. Many of the mentioned applications are related to the fact that acrylic esters are susceptible of polymerization due to their vinyl group [1]. For this reason, many studies exist on this topic which are conducted by spectroscopic techniques [7-9] or using the density functional theory [10,11]. The investigation of liquid mixtures containing acrylic esters is also of great importance since the production of their higher homologous is performed by transesterification reactions in which a methyl ester is reacted with an alcohol of the desired chain length in an inert medium, for example an aliphatic hydrocarbon. In this work, binary systems formed by an acrylic ester and alkane, or 1-alkanol are investigated. The research has two aspects. Firstly, interactional and structural effects in the solutions are investigated by means of a data base which contains experimental measurements on vapor-liquid equilibria (VLE), and excess molar functions: enthalpies ($H_{\mathrm{m}}^{\mathrm{E}}$), volumes ($V_{\mathrm{m}}^{\mathrm{E}}$) and isobaric heat capacities ($C_{p\mathrm{m}}^{\mathrm{E}}$). In addition, when the required data are available, the isochoric excess molar internal energies ($U_{V\mathrm{m}}^{\mathrm{E}}$) are also considered. Secondly, the systems are studied in terms of DISQUAC [12], Flory [13], the Kirkwood-Buff integrals formalism [14], which is concerned with the study of fluctuations in the number of molecules of each component, and of the cross fluctuations, and UNIFAC (Dortmund) [15]. Thus, the DISQUAC interaction parameters for contacts involving the COO group in acrylic esters are determined. This is relevant since the Kirkwood-Buff integrals have been determined using DISQUAC, a method which has been proved to provide reliable values of the mentioned magnitudes [16,17]. In addition, and as in other applications [18-20], orientational effects are studied using the Flory model. DISQUAC results are compared with UNIFAC calculations using interaction parameters from the literature [21]. This research is a continuation of previous works on systems containing esters. Particularly, we have investigated orientational and steric effects in *n*-alkanoate + *n*-alkane mixtures [18], and the possibility that certain *n*-alkanoates can adopt quasi-cyclic structures (folding) in the mentioned solutions [22]. On the other hand, dipolar interactions in systems with aromatic alkanoates have been studied from liquid-liquid equilibria measurements [23] and 1-alkanol + *n*-alkanoate mixtures using DISQUAC [24].

# 2. Models

## 2.1. DISQUAC

Some relevant features of the model are highlighted. (i) It is based on the rigid lattice theory developed by Guggenheim [25]. (ii) The geometrical parameters (total molecular volumes, $r_{\mathrm{i}}$, surfaces, $q_{\mathrm{i}}$, and molecular surface fractions, $\alpha_{\mathrm{si}}$) of the mixture compounds are calculated additively using of the group volumes $R_{\mathrm{G}}$ and surfaces $Q_{\mathrm{G}}$ recommended by Bondi [26]. The volume $R_{\mathrm{CH4}}$ and surface $Q_{\mathrm{CH4}}$ of methane are taken arbitrarily as volume and surface units [27]. The geometrical parameters for the groups involved in acrylic esters and the values of $r_{\mathrm{i}}$, $q_{\mathrm{i}}$, and $\alpha_{\mathrm{Si}}$ of these compounds are listed in Table 1. For other groups, the corresponding values are available in the literature [27,28]. (iii) The excess molar functions are calculated by the addition of two contributions: dispersive (DIS) and quasichemical (QUAC). That is, the partition function is factorized into two terms related, respectively, to London dispersion forces, and to the anisotropy of the field forces created by the solution molecules. For the excess molar Gibbs energy, $G_{\mathrm{m}}^{\mathrm{E}}$, a combinatorial term, $G_{\mathrm{m}}^{\mathrm{E,COMB}}$, represented by the Flory-Huggins equation, must be also included [29,30]:

$$G_{\mathrm{m}}^{\mathrm{E}} = G_{\mathrm{m}}^{\mathrm{E,COMB}} + G_{\mathrm{m}}^{\mathrm{E,DIS}} + G_{\mathrm{m}}^{\mathrm{E,QUAC}} \tag{1}$$

$$H_{\mathrm{m}}^{\mathrm{E}} = H_{\mathrm{m}}^{\mathrm{E,DIS}} + H_{\mathrm{m}}^{\mathrm{E,QUAC}} \tag{2}$$

(iv) The interaction parameters depend on the molecular structure. (v) The same coordination number, $z = 4$, is used for any polar contact. This is a shortcoming of DISQUAC, partially removed using interaction parameters dependent on the molecular structure. (vi) In addition, it is assumed that no volume change exists upon mixing ($V_{\mathrm{m}}^{\mathrm{E}}$ = 0.) The equations to calculate $G_{\mathrm{m}}^{\mathrm{E}}$ and $H_{\mathrm{m}}^{\mathrm{E}}$ can be found elsewhere [29,30]. The temperature dependence of the interaction parameters is expressed in terms of the DIS and QUAC interchange coefficients [29,30], $C_{\mathrm{st,l}}^{\mathrm{DIS}}$; $C_{\mathrm{st,l}}^{\mathrm{QUAC}}$ where s $\neq$ t are two contact surfaces present in the mixture and $l = 1$ (Gibbs energy; $C_{\mathrm{st,1}}^{\mathrm{DIS/QUAC}} = \frac{g_{\mathrm{st}}^{\mathrm{DIS/QUAC}}(T_0)}{RT_0}$); $l = 2$ (enthalpy, $C_{\mathrm{st,2}}^{\mathrm{DIS/QUAC}} = \frac{h_{\mathrm{st}}^{\mathrm{DIS/QUAC}}(T_0)}{RT_0}$); $l = 3$ (heat capacity, $C_{\mathrm{st,3}}^{\mathrm{DIS/QUAC}} = \frac{c_{p\mathrm{st}}^{\mathrm{DIS/QUAC}}(T_0)}{R}$). $T_0$ = 298.15 K stands for the scaling temperature and $R$, is the gas constant. The equations are [29,30]:

$$\frac{g_{\mathrm{st}}^{\mathrm{DIS/QUAC}}}{RT} = C_{\mathrm{st,1}}^{\mathrm{DIS/QUAC}} + C_{\mathrm{st,2}}^{\mathrm{DIS/QUAC}} \left[\frac{T_0}{T} - 1\right] + C_{\mathrm{st,3}}^{\mathrm{DIS/QUAC}} \left[\ln\left(\frac{T_0}{T}\right) - \frac{T_0}{T} + 1\right] \tag{3}$$

$$\frac{h_{\mathrm{st}}^{\mathrm{DIS/QUAC}}}{RT} = C_{\mathrm{st,2}}^{\mathrm{DIS/QUAC}} \frac{T_0}{T} - C_{\mathrm{st,3}}^{\mathrm{DIS/QUAC}} \left(\frac{T_0}{T} - 1\right) \tag{4}$$

$$\frac{c_{\mathrm{pst}}^{\mathrm{DIS/QUAC}}}{R} = C_{\mathrm{st,3}}^{\mathrm{DIS/QUAC}} \tag{5}$$

**Table 1**. Relative group increments for molecular volumes, $R_{\mathrm{G}} = V_{\mathrm{G}}/V_{\mathrm{CH_4}}$, and areas, $Q_{\mathrm{G}} = A_{\mathrm{G}}/A_{\mathrm{CH_4}}$, calculated by Bondi’s method [26] ($V_{\mathrm{CH_4}}$ = 17.12 $10^{-6}$ $\mathrm{m^3\ mol^{-1}}$, $Q_{\mathrm{CH_4}}$ = 2.9 $10^5$ $\mathrm{m^2\ mol^{-1}}$) for different groups considered in this work. Volumes, $r_{\mathrm{i}}$, total surfaces, $q_{\mathrm{i}}$, and surface fractions, $\alpha_{\mathrm{si}}$ (s = a ($CH_3$, $CH_2$, $=CH_2$, =C-H, =C-); s = k (COO)) calculated from the group increments $R_{\mathrm{G}}$ and $Q_G$ for acrylic esters are also included.

| group | $R_{\mathrm{G}}$ | $Q_{\mathrm{G}}$ | compound | $r_{\mathrm{i}}$ | $q_{\mathrm{i}}$ | $\alpha_{\mathrm{ai}}$ | $\alpha_{\mathrm{ki}}$ |
| --- | --- | --- | --- | --- | --- | --- | --- |
| $CH_3$ [27] | 0.79848 | 0.73103 | methyl acrylate | 2.8902 | 2.5034 | 0.6970 | 0.3030 |
| $CH_2$ [27] | 0.59755 | 0.46552 | ethyl acrylate | 3.4877 | 2.9689 | 0.7445 | 0.2555 |
| $=CH_2$ [39] | 0.69743 | 0.64137 | methyl methacrylate | 3.4877 | 2.9689 | 0.7445 | 0.2555 |
| =C-H [39] | 0.49474 | 0.37241 | butyl methacrylate | 5.2804 | 4.3655 | 0.8262 | 0.1738 |
| =C- [39] | 0.2938 | 0.1069 | | | | | |
| COO [48] | 0.89953 | 0.75862 | | | | | |

## 2.2. UNIFAC (Dortmund)

This version of UNIFAC [15] differs from original UNIFAC [31] by the combinatorial term and the temperature dependence of the interaction parameters. The equations to calculate $G_{\mathrm{m}}^{\mathrm{E}}$ and $H_{\mathrm{m}}^{\mathrm{E}}$ [30] are derived from the fundamental equation for the activity coefficient $\gamma_{\mathrm{i}}$ of component i:

$$\ln \gamma_{\mathrm{i}} = \ln \gamma_{\mathrm{i}}^{\mathrm{COMB}} + \ln \gamma_{\mathrm{i}}^{\mathrm{RES}} \tag{6}$$

where $\ln \gamma_{\mathrm{i}}^{\mathrm{COMB}}$ and $\ln \gamma_{\mathrm{i}}^{\mathrm{RES}}$ are, respectively, the combinatorial and residual terms. In UNIFAC (Dortmund), a new main group COO (No. 41) is defined for acrylic esters, which are built by this group and by the main groups No. 1 ($CH_3$) and No 2. (C=C). The two latter include different subgroups which have different geometrical parameters, but the subgroups within the same main group are assumed to have identical group energy-interaction parameters. It should be also mentioned that two main groups are defined for alkanols: No. 5 (OH) used for primary, secondary or tertiary alkanols, and No. 6 ($CH_3OH$) used for systems with methanol.

The geometrical parameters, the relative van der Waals volumes, and the relative van der Waals surfaces of the different subgroups are not calculated from molecular parameters like in the original UNIFAC but fit together with the interaction parameters to the experimental values of the thermodynamic properties considered. In this study, the geometrical and interaction parameters for the involved groups were taken from the literature and used without modification [21].

## 2.3. Flory model

A summary of the basic hypotheses of the theory can be encountered elsewhere [13, 20]. We explicitly underline that random mixing is a fundamental assumption of the model. The Flory equation of state is:

$$\frac{\bar{P}\bar{V}}{\bar{T}} = \frac{\bar{V}^{1/3}}{\bar{V}^{1/3} - 1} - \frac{1}{\bar{V}\bar{T}} \tag{7}$$

In this equation, $\bar{V} = V_{\mathrm{m}}/V_{\mathrm{m}}^*$; $\bar{P} = P/P^*$ and $\bar{T} = T/T^*$ are, respectively, the reduced properties: volume, pressure and temperature. Equation (7) holds for pure liquids and liquid mixtures. For pure liquids, the reduction parameters, $V_{\mathrm{mi}}^*$, $P_{\mathrm{i}}^*$ and $T_{\mathrm{i}}^*$ are determined from their data on molar volumes, ($V_{\mathrm{mi}}$), isobaric expansion coefficients ($\alpha_{p\mathrm{i}}$), and isothermal compressibilities ($\kappa_{T\mathrm{i}}$). For mixtures, the equations needed to calculate the reduction parameters can be found elsewhere [20]. $H_{\mathrm{m}}^{\mathrm{E}}$ values are determined from:

$$H_{\mathrm{m}}^{\mathrm{E}} = \frac{x_1 V_{\mathrm{m}1}^* \theta_2 X_{12}}{\bar{V}} + x_1 V_{\mathrm{m}1}^* P_1^* \left( \frac{1}{\bar{V}_1} - \frac{1}{\bar{V}} \right) + x_2 V_{\mathrm{m}2}^* P_2^* \left( \frac{1}{\bar{V}_2} - \frac{1}{\bar{V}} \right) \tag{8}$$

where all the symbols have their usual meaning [20]. The reduced volume of the mixture, $\bar{V}$, in equation (8) is obtained from equation (7). That is, $V_{\mathrm{m}}^{\mathrm{E}}$ can be also calculated:

$$V_{\mathrm{m}}^{\mathrm{E}} = (x_1 V_{\mathrm{m}1}^* + x_2 V_{\mathrm{m}2}^*)(\bar{V} - \varphi_1 \bar{V}_1 - \varphi_2 \bar{V}_2) \tag{9}$$

## 2.4. Kirkwood-Buff integrals

These integrals are determined from [32,33]:

$$G_{\mathrm{ij}} = \int_0^\infty (g_{\mathrm{ij}} - 1) 4\pi r^2 \, dr \tag{10}$$

where, $g_{\mathrm{ij}}$ is the radial distribution function (the probability of finding a molecule of species i in a volume element at the distance $r$ of the center of a molecule of type j). This quantity provides useful information about the mixture structure at microscopic level. Briefly, the values of $G_{\mathrm{ij}}$ can be interpreted as follows: positive values represent the excess of molecules of the type i in the space around a given molecule of kind j, and attractive interactions between molecules of i and j exist. Negative values of $G_{\mathrm{ij}}$ indicate that i-i and j-j interactions are predominant over i-j interactions [32,34]. The Kirkwood-Buff integrals can be derived from thermodynamic data: chemical potentials; partial molar volumes and isothermal compressibilities. For binary mixtures, the resulting equations are [32,35]:

$$G_{\mathrm{ii}} = RT\kappa_T + \frac{x_{\mathrm{j}} \bar{V}_{\mathrm{mj}}^2}{x_{\mathrm{i}} V_{\mathrm{m}} D} - \frac{V_{\mathrm{m}}}{x_{\mathrm{i}}} \qquad (\mathrm{i,j} = 1,2) \tag{11}$$

$$G_{12} = G_{21} = RT\kappa_T - \frac{\bar{V}_{\mathrm{m1}} \bar{V}_{\mathrm{m2}}}{V_{\mathrm{m}} D} \tag{12}$$

where $x_{\mathrm{i}}$ and $\bar{V}_{\mathrm{mi}}$ are the mole fraction and the partial molar volume of component i, respectively (i = 1,2) and $\kappa_T$, the isothermal compressibility of the mixture. $D$ is defined as:

$$D = 1 + \frac{x_1 x_2}{RT} \left( \frac{\partial^2 G_{\mathrm{m}}^{\mathrm{E}}}{\partial x_1^2} \right)_{P,T} \tag{13}$$

The $G_{\mathrm{ij}}$ integrals allow to estimate the linear coefficients of preferential solvation [36]:

$$\begin{gathered} \delta_{\mathrm{ii}}^0 = x_{\mathrm{i}} x_{\mathrm{j}} (G_{\mathrm{ii}} - G_{\mathrm{ij}}) \\ \delta_{\mathrm{ij}}^0 = x_{\mathrm{i}} x_{\mathrm{j}} (G_{\mathrm{ij}} - G_{\mathrm{jj}}) \end{gathered} \tag{14}$$

which are useful quantities to determine the local mole fractions of the i species around the central j molecule [35]. Note that from eqs. (11), $\delta_{21}^0 = -\delta_{11}^0$ and $\delta_{12}^0 = -\delta_{22}^0$.

# 3. Estimation of interaction parameters

## 3.1. DISQUAC

For the sake of simplicity, in this study acrylic esters have been considered that are built by two types of surfaces: (i) type a, “aliphatic” ($CH_3$, $CH_2$, $CH_2$=, =CH-, =C-); (ii) type k, alkanoate (COO). The former means that, from an interactional point of view, no distinction is made between, e.g., the $CH_2$ and =CH-, groups. This is quite acceptable since the excess properties of *n*-alkane + *n*-alkene mixtures are rather low. For example, for the system 1-pentene + pentane, $G_{\mathrm{m}}^{\mathrm{E}}$ = 95 J $\mathrm{mol}^{-1}$ [37] and $H_{\mathrm{m}}^{\mathrm{E}}$ = 53 J $\mathrm{mol}^{-1}$ for the 1-hexene + hexane mixture [38] (results given at equimolar composition and 298.15 K). Consequently, the alkene + *n*-alkane mixtures are characterized by small DIS interaction parameters for the contacts between the ($CH_3$, $CH_2$) and (=$CH_2$; =CH-; =C-) groups [39]. On the other hand, it is remarkable that the same geometrical parameters of the COO group are used in *n*-alkanoates and acrylic esters, in such way that mixtures with any of these compounds differ by the interaction parameters. The general procedure applied when estimating the DISQUAC interaction parameters have been given elsewhere [29,30].

#### 3.1.1. *Acrylic ester + n-alkane*

These systems are characterized by two surfaces: type a in acrylic esters and *n*-alkanes, and type k in esters. The two surfaces generate only one contact (a,k), whose interchange coefficients are listed in Table 2. Since $H_{\mathrm{m}}^{\mathrm{E}}$ data at temperatures different to 298.15 K are not available, we have taken $C_{\mathrm{ak,3}}^{\mathrm{DIS/QUAC}} = 0$.

**Table 2**. Dispersive (DIS) and quasichemical (QUAC) interchange coefficients, $C_{\mathrm{sk,l}}^{\mathrm{DIS}}$ and $C_{\mathrm{sk,l}}^{\mathrm{QUAC}}$, for (s,k) contacts[a] in ester (1) + organic solvent mixtures (2) mixtures ($l$ = 1, Gibbs energy; $l$ = 2, enthalpy; $l$ = 3, heat capacity).

| ester | Contact (s,k) | $C_{\mathrm{sk,1}}^{\mathrm{DIS}}$ | $C_{\mathrm{sk,2}}^{\mathrm{DIS}}$ | $C_{\mathrm{sk,3}}^{\mathrm{DIS}}$ | $C_{\mathrm{sk,1}}^{\mathrm{QUAC}}$ | $C_{\mathrm{sk,2}}^{\mathrm{QUAC}}$ | $C_{\mathrm{sk,3}}^{\mathrm{QUAC}}$ |
| --- | --- | --- | --- | --- | --- | --- | --- |
| methyl acrylate | (a,k) | 3.6 | 1.6 | − | 1.8 | 7 | − |
| ethyl acrylate | (a,k) | 2.9[b] | 1.2 | − | 1.8 | 7 | − |
| methyl methacrylate | (a,k) | 3.15 | 0.34 | − | 1.8 | 7 | − |
| | (c,k) | 3.1 | 0.55 | − | 1.8 | 7 | − |
| | (h,k)[c] | 2.5 | −6.7 | 11 | 2.2 | 10 | −2 |
| | (h,k)[d] | 3.05 | −5.7 | 17 | 2.2 | 10 | −2 |
| butyl methacrylate | (a,k) | 3.15[b] | −1.95 | − | 1.8 | 7 | − |

[a] Type a, $CH_3$, $CH_2$, in *n*-alkanes, acrylic esters, or 1-alkanols, or $=CH_2$; =CH-; =C- in acrylic esters; type c, c-$CH_2$ in cyclohexane; type h, OH in 1-alkanols, type k, COO in acrylic esters. [b] Estimated value. [c] In methanol systems. [d] In mixtures with 1-alkanols ≥ ethanol.

#### 3.1.2. *Acrylic ester + cyclohexane*

Three surfaces exist in these solutions: type a, in acrylic esters, type c, (c-$CH_2$) in cyclohexane and type k, in the acrylate. We have then three contacts (a,c), (a,k) and (c,k). The interaction parameters for the (a,c) contacts are purely dispersive and assumed to be equal to those for cyclohexane + *n*-alkane systems [40]. Since the interaction parameters for the (a,k) contacts have been determined, only those of the (c,k) must be fitted (see Table 2). This was done assuming that the QUAC interchange coefficients for the (a,k) and (c,k) contacts are the same. This approach is commonly used when applying DISQUAC to solute + *n*-alkane or + cyclohexane systems [41-44].

#### 3.1.3. *Acrylic ester + 1-alkanol*

These mixtures are built by three surfaces: type a (in esters or 1-alkanols); type h (OH in 1-alkanols) and type k in esters. In consequence, three contacts are generated: (a,h), (a,k) and (h,k). The interaction parameters for the (a,h) contacts have been previously determined from the study of 1-alkanol + *n*-alkane systems [28], and since the interaction parameters for the (a,k) contacts are already known, only those for the (h,k) contacts must be determined. The coefficients $C_{\mathrm{hk,1}}^{\mathrm{DIS/QUAC}}$ (l =1,2,3) are collected in Table 2.

### 3.2. Estimation of the Flory interaction parameter

For acrylic esters, values of $V_{\mathrm{mi}}$, $\alpha_{p\mathrm{i}}$, $\kappa_{T\mathrm{i}}$ and of reduction parameters at 298.15 K are listed in Table 3. The corresponding values for alkanes were taken from previous studies [19]. The interaction parameters,$X_{12}$, were determined from experimental $H_{\mathrm{m}}^{\mathrm{E}}$ data at equimolar composition and 298.15 K using the method provided in reference [45]. They are listed in Table 4.

**Table 3**. Physical constants[a] of pure acrylic esters at 298.15 K and at atmospheric pressure.

| Ester | $V_{mi}$/ $cm^3 mol^{-1}$ | $\alpha_{pi}$/ $10^{-3} K^{-1}$ | $\kappa_{Ti}$/ $10^{-12} Pa^{-1}$ | $V_{mi}^*$/ $cm^3 mol^{-1}$ | $P_i^*$/ $J\ cm^{-3}$ | $\mu_i$/D | $\bar{\mu}_i$ | $n_{Di}$ | $\alpha_i/10^{-24}$ $cm^3 mol^{-1}$ |
|---|---|---|---|---|---|---|---|---|---|
| methyl acrylate | 90.70[95] | 1.30[95] | 1054[b] | 69.44 | 627.3 | 1.76[56] | 0.703 | 1.40024[95] | 8.8 |
| ethyl acrylate | 109.39[95] | 1.27[95] | 1066[c] | 84.11 | 600.8 | 1.73[56] | 0.633 | 1.40357[95] | 10.6 |
| butyl acrylate | 143.35[95] | | | | | 1.72[56] | 0.550 | 1.41632[95] | 14.3 |
| methyl methacrylate | 106.79[61] | 1.22[98] | 980[d] | 82.70 | 618.7 | 1.67[56] | 0.620 | 1.41198[75] | 10.5 |
| butyl methacrylate | 159.69[99] | 1.07[99] | 913[c] | 126.55 | 556.4 | 1.84[56] | 0.557 | 1.42382[100] | 16.1 |

[a] $V_{mi}$, molar volume, $\alpha_{pi}$, isobaric thermal expansion coefficient; $\kappa_{Ti}$ , isothermal compressibility; $V_{mi}^*$ and $P_i^*$, reduction parameters for volume and pressure, respectively; $\mu_i$, dipole moment; $\bar{\mu}_i$, effective dipole moment; $n_{Di}$, refractive index; $\alpha_i$, mean polarizability. [b] Determined using $\kappa_{Si}$= 771 $10^{-12}$ $Pa^{-1}$ [95] and $C_{pmi}$= 161.5 J $mol^{-1}$ $K^{-1}$ [96]. [c] Estimated using the Manzini-Crescenzi method [97]. [d] Determined using $\kappa_{Si}$= 739 $10^{-12}$ $Pa^{-1}$ and $C_{pmi}$= 192.7 J $mol^{-1}$ $K^{-1}$ [98].

**Table 4**. Molar excess enthalpies, $H_m^E$, at equimolar composition, 298.15 K and at atmospheric pressure for acrylic ester (1) + organic solvent (2) mixtures.

| solvent | $N$[a] | $X_{12}$[b]/J $cm^{-3}$ | $H_m^E$/J $mol^{-1}$ | | dev($H_m^E$) [c] | | | | Ref. |
|---|---|---|---|---|---|---|---|---|---|
| | | | Exp. | DQ[d] | Exp. | DQ[d] | UNIF[e] | Flory[f] | |
| methyl acrylate (1) + *n*-alkane (2) | | | | | | | | | |
| $n$-$C_5$ | 16 | 74.30 | 1484 | 1463 | 0.007 | 0.033 | 0.158 | 0.015 | 51 |
| $n$-$C_7$ | 18 | 80.14 | 1740 | 1691 | 0.004 | 0.021 | 0.150 | 0.047 | 51 |
| $n$-$C_9$ | 20 | 82.39 | 1878 | 1868 | 0.005 | 0.023 | 0.119 | 0.052 | 51 |
| $n$-$C_{13}$ | 18 | 86.49 | 2100 | 2129 | 0.005 | 0.048 | 0.088 | 0.056 | 51 |
| $n$-$C_{15}$ | 18 | 88.82 | 2206 | 2227 | 0.005 | 0.050 | 0.079 | 0.054 | 51 |
| $n$-$C_{17}$ | 18 | 90.37 | 2292 | 2310 | 0.004 | 0.056 | 0.073 | 0.054 | 51 |
| ethyl acrylate (1) + *n*-alkane (2) | | | | | | | | | |
| $n$-$C_5$ | 18 | 50.31 | 1126 | 1148 | 0.006 | 0.030 | 0.084 | 0.023 | 51 |
| $n$-$C_7$ | 17 | 54.39 | 1336 | 1342 | 0.007 | 0.016 | 0.085 | 0.046 | 51 |
| $n$-$C_9$ | 20 | 57.29 | 1482 | 1496 | 0.006 | 0.017 | 0.051 | 0.041 | 51 |
| $n$-$C_{13}$ | 17 | 62.73 | 1735 | 1725 | 0.005 | 0.014 | 0.050 | 0.033 | 51 |
| $n$-$C_{15}$ | 17 | 65.06 | 1843 | 1813 | 0.005 | 0.019 | 0.047 | 0.038 | 51 |
| $n$-$C_{17}$ | 17 | 66.30 | 1921 | 1888 | 0.005 | 0.027 | 0.039 | 0.040 | 51 |
| methyl methacrylate (1) + *n*-alkane (2) | | | | | | | | | |
| $n$-$C_5$ | 19 | 56.91 | 1253 | 1148 | 0.0001 | 0.136 | 0.165 | 0.069 | 61 |
| $n$-$C_6$ | 15 | 56.80 | 1323 | 1251 | 0.0004 | 0.098 | 0.128 | 0.049 | 61 |
| | | 48.86 | 1137 | 1142 | 0.001 | 0.008 | 0.043 | 0.044 | 52 |
| $n$-$C_7$ | 21 | 55.60 | 1347 | 1342 | 0.0003 | 0.050 | 0.114 | 0.043 | 61 |
| | | 49.80 | 1206 | 1226 | 0.0008 | 0.016 | 0.044 | 0.037 | 52 |
| $n$-$C_{10}$ | 26 | 56.67 | 1480 | 1430 | 0.0004 | 0.032 | 0.060 | 0.023 | 61 |
| $n$-$C_{12}$ | 24 | 58.59 | 1579 | 1536 | 0.0004 | 0.034 | 0.056 | 0.039 | 61 |
| $C_6H_{12}$ | 11 | 55.76 | 1228 | 1233 | 0.0003 | 0.006 | 0.057 | 0.131 | 64 |
| methanol | 19 | 88.30 | 969 | 983 | 0.003 | 0.015 | 0.010 | 0.181 | 78 |
| ethanol | 19 | 82.33 | 1196 | 1194 | 0.002 | 0.010 | 0.018 | 0.139 | 78 |
| butyl methacrylate (1) + *n*-alkane (2) | | | | | | | | | |
| hexane[g] | 6 | 20.19 | 600 | 570 | 0.002 | 0.095 | 0.132 | 0.033 | 53 |

[a] Number of data points. [b] Flory interaction parameter. [c] Equation (15). [d] DISQUAC value obtained using interchange coefficients from Table 2. [e] UNIFAC results using interaction parameters from the literature [21,101]. [f] Flory results obtained using the present $X_{12}$ values. [g] $T$ = 293 K.

# 4. Theoretical results

Results on $H_m^E$ from DISQUAC, UNIFAC and Flory models are collected in Table 4 (see Figures 1-4). Table 4 also contains relative deviations for $H_m^E$ defined by:

$$\mathrm{dev}(H_{\mathrm{m}}^{\mathrm{E}}) = \left( \frac{1}{N} \sum \left[ \frac{H_{\mathrm{m,exp}}^{\mathrm{E}} - H_{\mathrm{m,calc}}^{\mathrm{E}}}{H_{\mathrm{m,exp}}^{\mathrm{E}}(x_1 = 0.5)} \right]^2 \right)^{1/2} \tag{15}$$

where $H_{\mathrm{m,calc}}^{\mathrm{E}}$ is the $H_{\mathrm{m}}^{\mathrm{E}}$ value determined using, in each case, any of the models mentioned above. Table 5 lists DISQUAC results on VLE (see Figures 5 and S1, supplementary material) together with the relative standard deviation for pressure defined by:

$$\sigma_{\mathrm{r}}(P) = \left( \frac{1}{N} \sum \left[ \frac{P_{\mathrm{exp}} - P_{\mathrm{calc}}}{P_{\mathrm{exp}}} \right]^2 \right)^{1/2} \tag{16}$$

where $P_{\mathrm{calc}}$ stands for pressure values calculated according DISQUAC. In equations (15) and (16), $N$ is the number of data points. DISQUAC results on $C_{p\mathrm{m}}^{\mathrm{E}}$ for 1-alkanol + methyl methacrylate systems are shown in Figure 6. The model describes correctly this excess function. Values of $V_{\mathrm{m}}^{\mathrm{E}}$ obtained from the Flory model are shown in Table S1. It is clear that the model largely overestimates the interactional contribution to $V_{\mathrm{m}}^{\mathrm{E}}$. On the other hand, the linear coefficients of preferential solvation, $\delta_{\mathrm{ij}}^{0}$, are collected in Table 6 (Figures 7,8), together with the source of the used experimental data on $V_{\mathrm{m}}^{\mathrm{E}}$. Calculations were conducted using $\kappa_T$ values obtained from $\kappa_T = \Phi_1 \kappa_{T1} + \Phi_2 \kappa_{T2}$ (where $\Phi_{\mathrm{i}} = x_{\mathrm{i}} V_{\mathrm{mi}}/(x_1 V_{\mathrm{m1}} + x_2 V_{\mathrm{m2}})$ is the volume fraction of the component i of the system), i.e., ideal behavior is assumed. This is a typical approach, which has not influence on the final calculations of the Kirkwood-Buff integrals [33,36]. Here, it is pertinent to remark that the excess isentropic compressibilities of methyl methacrylate mixtures are low in absolute value. [46,47] and the same behavior can be expected for $\kappa_T$. Along calculations, $G_{\mathrm{m}}^{\mathrm{E}}$ values were determined from DISQUAC using the interaction parameters determined in this work for systems with acrylic esters, or, in the case of *n*-alkanoate solutions, interaction parameters from the literature [24,48]. A comparison between experimental $\delta_{\mathrm{ii}}^{0}$ values and DISQUAC results is shown in Figure S2. We note that the model describes correctly the shape and magnitude of this property. At equimolar composition, deviations between experimental and theoretical results are 6% and 9% for $\delta_{11}^{0}$ and $\delta_{22}^{0}$, respectively.

**Table 5**. Molar excess Gibbs energies, $G_{\mathrm{m}}^{\mathrm{E}}$, at equimolar composition and temperature T for acrylic ester (1) + organic solvent (2) mixtures. Coordinates of the azeotropes ($x_{1\mathrm{az}}$, $P_{\mathrm{az}}$) are also given.

| Solvent | $T$/K | $N$[a] | $G_{\mathrm{m}}^{\mathrm{E}}$/J $mol^{-1}$ | | $\sigma_{\mathrm{r}}(P)$ [b] | | $x_{1\mathrm{az}}$ | | $P_{\mathrm{az}}$/kPa | | Ref. |
|---|---|---|---|---|---|---|---|---|---|---|---|
| | | | Exp. | DQ[c] | Exp. | DQ[c] | Exp. | DQ[c] | Exp. | DQ[c] | |
| methyl acrylate (1) + organic solvent (2) | | | | | | | | | | | |
| hexane | 337.85 | | | | | | 0.328 | 0.345 | 101.3 | 100.3 | 49 |
| heptane | 350.65 | | | | | | 0.758 | 0.690 | 101.3 | 107.3 | 49 |
| methanol | 335.05 | | | | | | 0.240 | 0.264 | 101.3 | 100.6 | 102 |
| | 335.95 | | | | | | 0.240 | 0.262 | 101.3 | 104.1 | 103 |
| ethanol | 346.65 | | | | | | 0.472 | 0.471 | 101.3 | 107.6 | 104 |
| ethyl acrylate (1) + organic solvent (2) | | | | | | | | | | | |
| methanol | 337.65 | | | | | | 0.156 | 0.081 | 101.3 | 101.0 | 104 |
| ethanol | 350.65 | | | | | | 0.273 | 0.178 | 101.3 | 102.9 | 104 |
| | 351.15 | | | | | | 0.120 | 0.176 | 101.3 | 104.9 | 105 |
| methyl methacrylate (1) + organic solvent (2) | | | | | | | | | | | |
| hexane | 333.15 | 16 | 598 | 599 | 0.002 | 0.008 (0.013)[d] | | | | | 106 |
| cyclohexane | 318.12 | 19 | 596 | 593 | 0.002 | 0.005 (0.022)[d] | 0.077 | 0.059 | 30.15 | 30.02 | 50 |
| | 348.14 | 17 | 540 | 540 | 0.001 | 0.003 (0.010)[d] | 0.091 | 0.081 | 85.74 | 85.50 | 50 |
| methanol | 313.15 | 18 | 855 | 831 | 0.004 | 0.015 (0.010)[d] | 0.067 | 0.075 | 35.8 | 35.9 | 75 |
| | 333.15 | 19 | 843 | 811 | 0.003 | 0.020 (0.010)[d] | 0.045 | 0.052 | 85.0 | 85.4 | 75 |
| | 337.75 | | | | | | 0.040 | 0.055 | 101.3 | 100.7 | 107 |
| ethanol | 313.15 | 15 | 799 | 784 | 0.003 | 0.007 (0.018)[d] | 0.266 | 0.253 | 19.7 | 19.7 | 76 |
| | 333.15 | 13 | 777 | 762 | 0.001 | 0.010 (0.021)[d] | 0.202 | 0.196 | 49.4 | 49.8 | 76 |
| 1-propanol | 365.9 | | | | | | 0.433 | 0.421 | 101.3 | 99.9 | 77 |

[a] Number of data points. [b] Equation (16). [c] DISQUAC value obtained using interchange coefficients from Table 2. [d] UNIFAC result obtained using interaction parameters from the literature [21,101].

**Table 6**. DISQUAC results[a] on linear coefficients of preferential solvation, $\delta_{\mathrm{ii}}^{0}$ , for the mixtures alkanoate (1) + heptane (2) mixtures and for 1-alkanol (1) + ester (2) at 298.15 K and composition $x_1$.

| System | $x_1$ | $\delta_{11}^{0}/\mathrm{cm^3\ mol^{-1}}$ | $\delta_{22}^{0}/\mathrm{cm^3\ mol^{-1}}$ | Ref.[b] |
|---|---|---|---|---|
| methyl acrylate (1) + $n\text{-}C_7$ (2) | 0.2 | 69.1 | 1.3 | [60] |
| | 0.4 | 148.6 | 43.9 | |
| | 0.6 | 182.4 | 144.0 | |
| | 0.8 | 58.7 | 112.3 | |
| methyl methacrylate (1) + $n\text{-}C_7$ (2) | 0.2 | 57.4 | 3.4 | [52] |
| | 0.4 | 95.8 | 32.5 | |
| | 0.6 | 81.0 | 67.5 | |
| | 0.8 | 27.4 | 52.5 | |
| methyl propanoate (1) + $n\text{-}C_7$ (2) | 0.2 | 68.0 | 2.5 | [108] |
| | 0.4 | 116.9 | 34.5 | |
| | 0.6 | 103.6 | 77.2 | |
| | 0.8 | 34.9 | 59.8 | |
| methyl butanoate (1) + $n\text{-}C_7$ (2) | 0.2 | 61.9 | 6.3 | [108] |
| | 0.4 | 90.6 | 35.5 | |
| | 0.6 | 66.2 | 59.6 | |
| | 0.8 | 21.4 | 43.1 | |
| methanol (1) + methyl methacrylate (2) | 0.2 | 74.9 | −4.6 | [78] |
| | 0.4 | 97.2 | 4.8 | |
| | 0.6 | 84.2 | 23.2 | |
| | 0.8 | 36.8 | 29.5 | |
| ethanol (1) + methyl methacrylate (2) | 0.2 | 76.2 | 1.8 | [78] |
| | 0.4 | 99.7 | 20.9 | |
| | 0.6 | 77.9 | 43.2 | |
| | 0.8 | 27.6 | 36.1 | |
| ethanol (1) + methyl butanoate (2) | 0.2 | 80.0 | 0.3 | [109] |
| | 0.4 | 95.2 | 14.7 | |
| | 0.6 | 71.0 | 30.8 | |
| | 0.8 | 27.2 | 28.2 | |

[a] Obtained using interchange coefficients listed in Table 2 or from the literature [24,48]. [b] References for the $V_{\mathrm{m}}^{\mathrm{E}}$ values used along calculations.

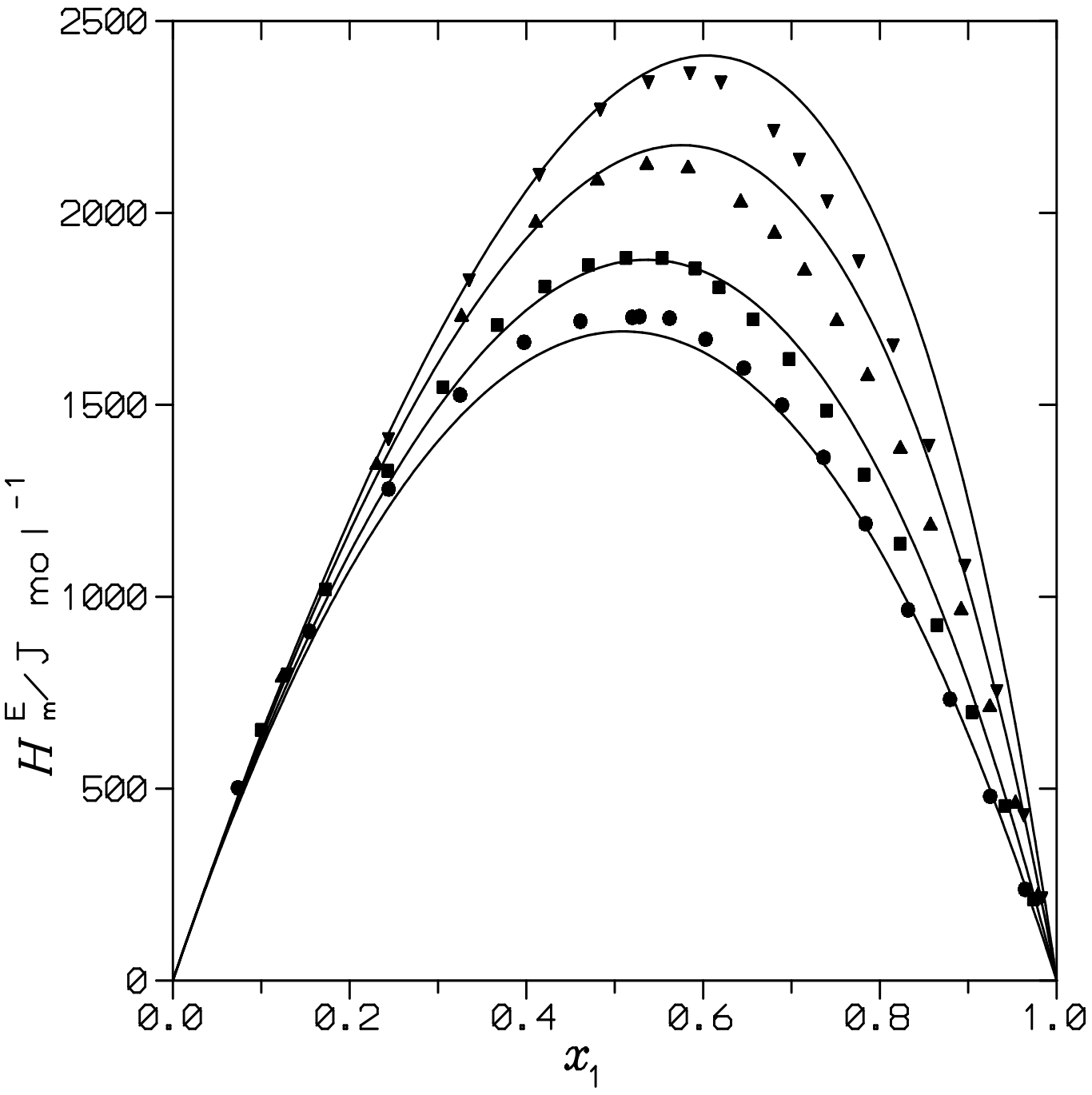

**Figure 1**. $H_m^E$ at 298.15 K and atmospheric pressure for methyl acrylate (1) + *n*-alkane (2) mixtures. Points, experimental results [51]: (●), heptane; (■), nonane; (▲), tridecane; (▼), heptadecane. Solid lines, DISQUAC calculations with interchange coefficients listed in Table 2.

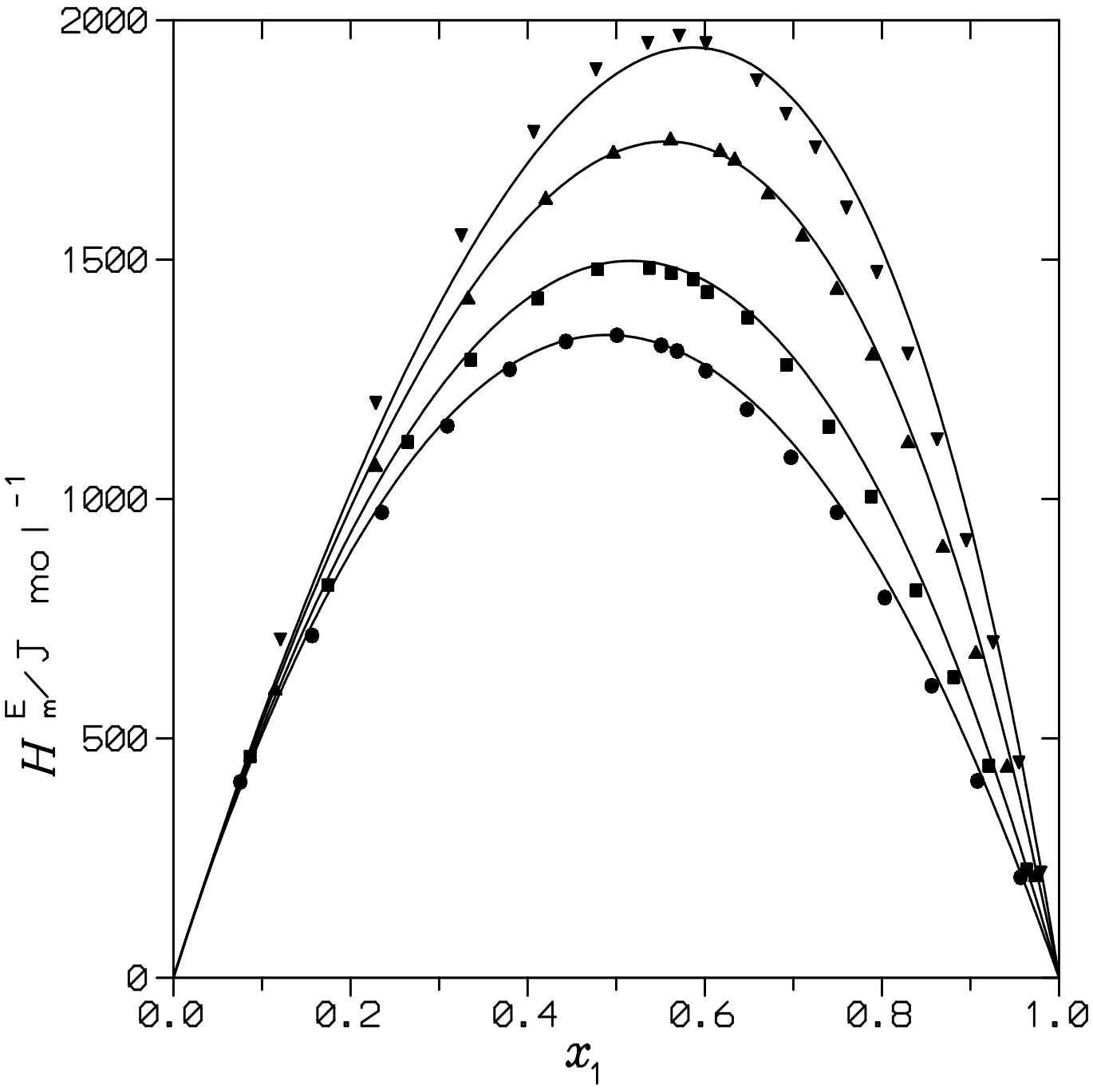

**Figure 2**. $H_m^E$ at 298.15 K and atmospheric pressure for ethyl acrylate (1) + *n*-alkane (2) mixtures. Points, experimental results [51]: (●), heptane; (■), nonane; (▲), tridecane; (▼), heptadecane. Solid lines, DISQUAC calculations with interchange coefficients listed in Table 2.

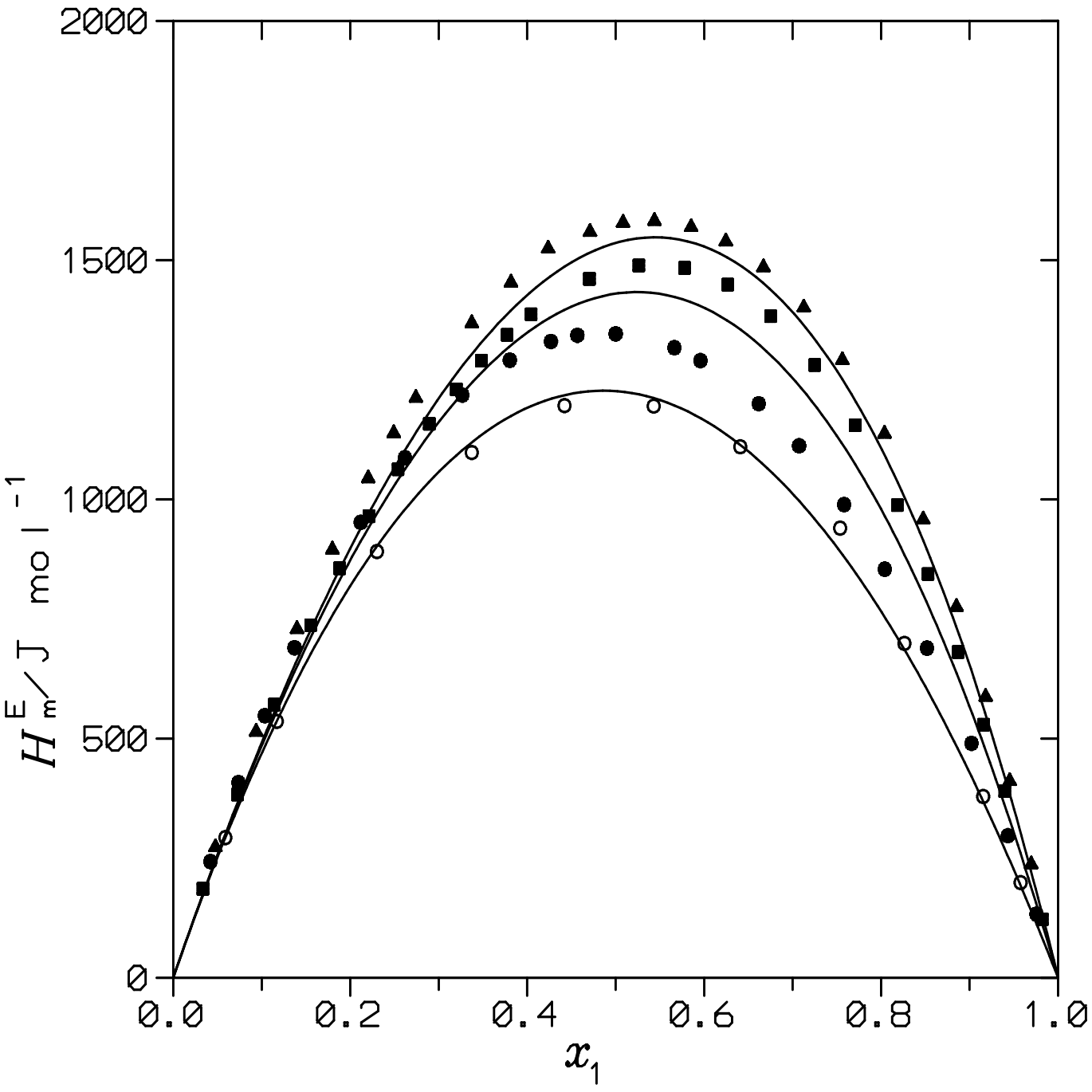

**Figure 3**. $H_m^E$ at 298.15 K and atmospheric pressure for methyl methacrylate (1) + *n*-alkane (2) mixtures. Points, experimental results: (●), heptane [61]; (O), heptane [52]; (■), decane [61]; (▲), dodecane [61]. Solid lines, DISQUAC calculations with interchange coefficients listed in Table 2.

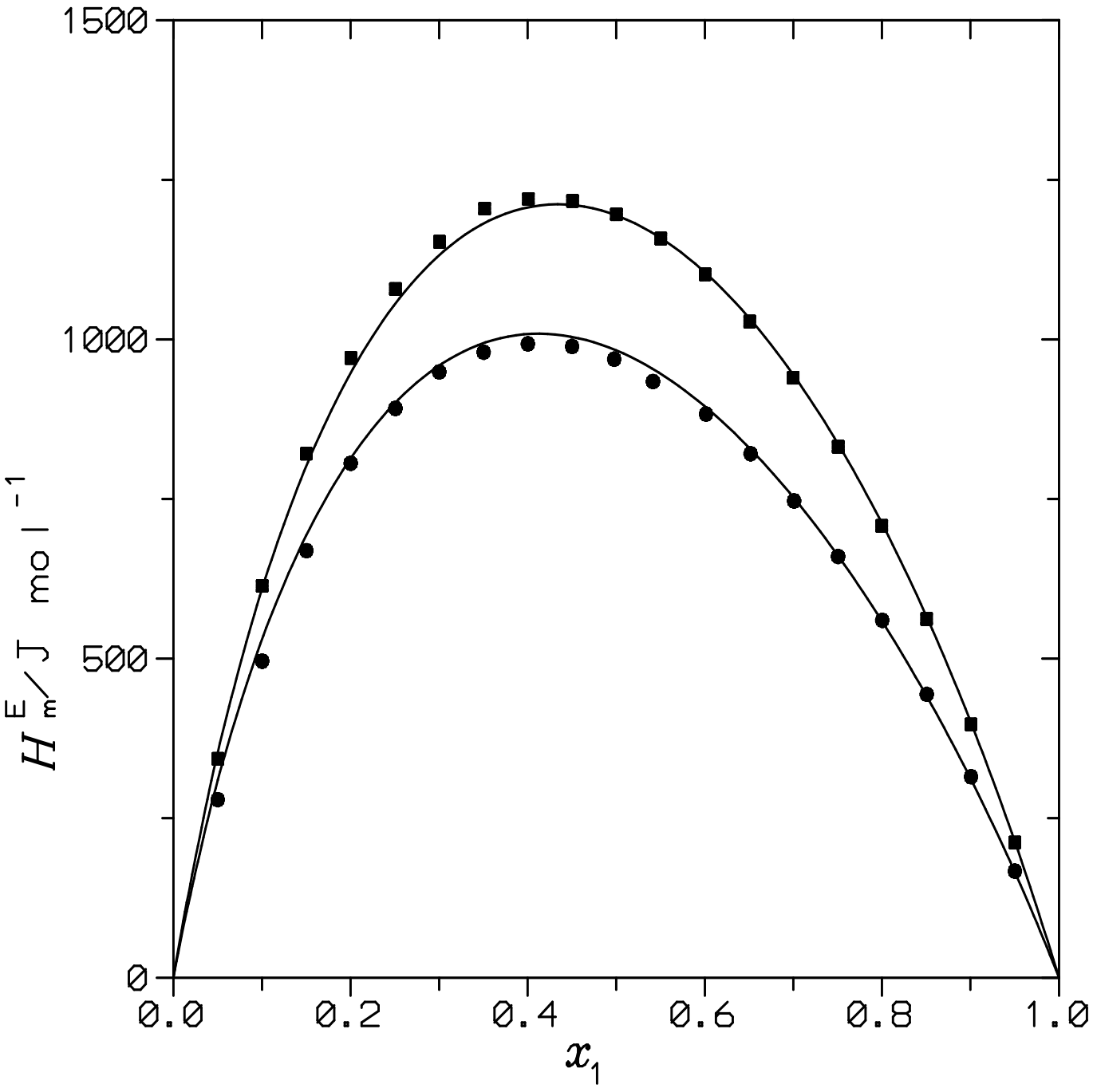

**Figure 4**. $H_m^E$ at 298.15 K and atmospheric pressure for 1-alkanol (1) + methyl methacrylate (2) mixtures. Points, experimental results [78]: (●), methanol; (■), ethanol. Solid lines, DISQUAC calculations with interchange coefficients listed in Table 2.

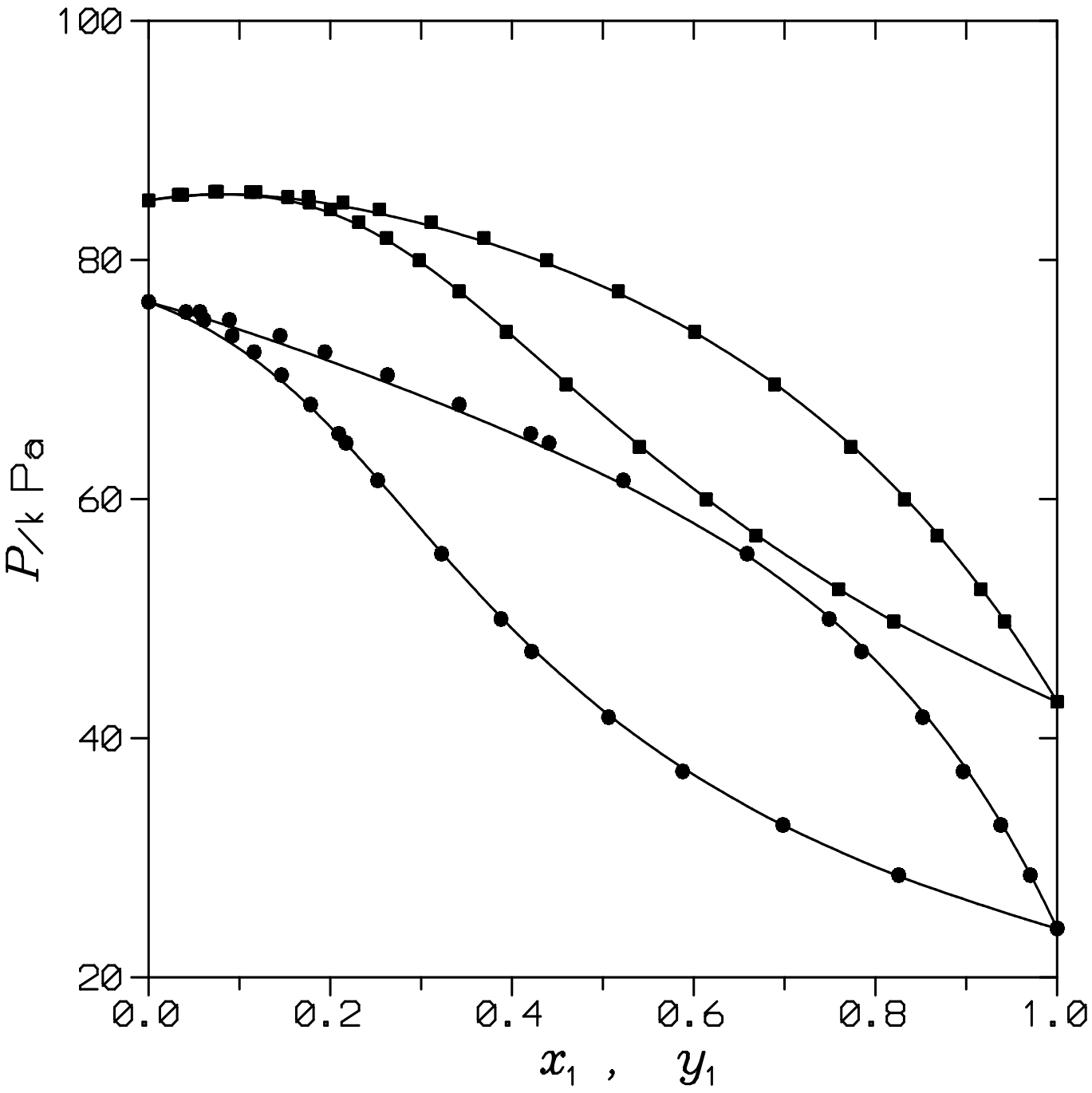

**Figure 5**. VLE for the systems methyl methacrylate (1) + hexane (2), or + cyclohexane (2) at temperature $T$. Points, experimental results: (●), hexane solution [106] ($T$ = 333.15 K); (■), mixture with cyclohexane [50] ($T$ = 348.15 K). Solid lines, DISQUAC calculations with interchange coefficients listed in Table 2.

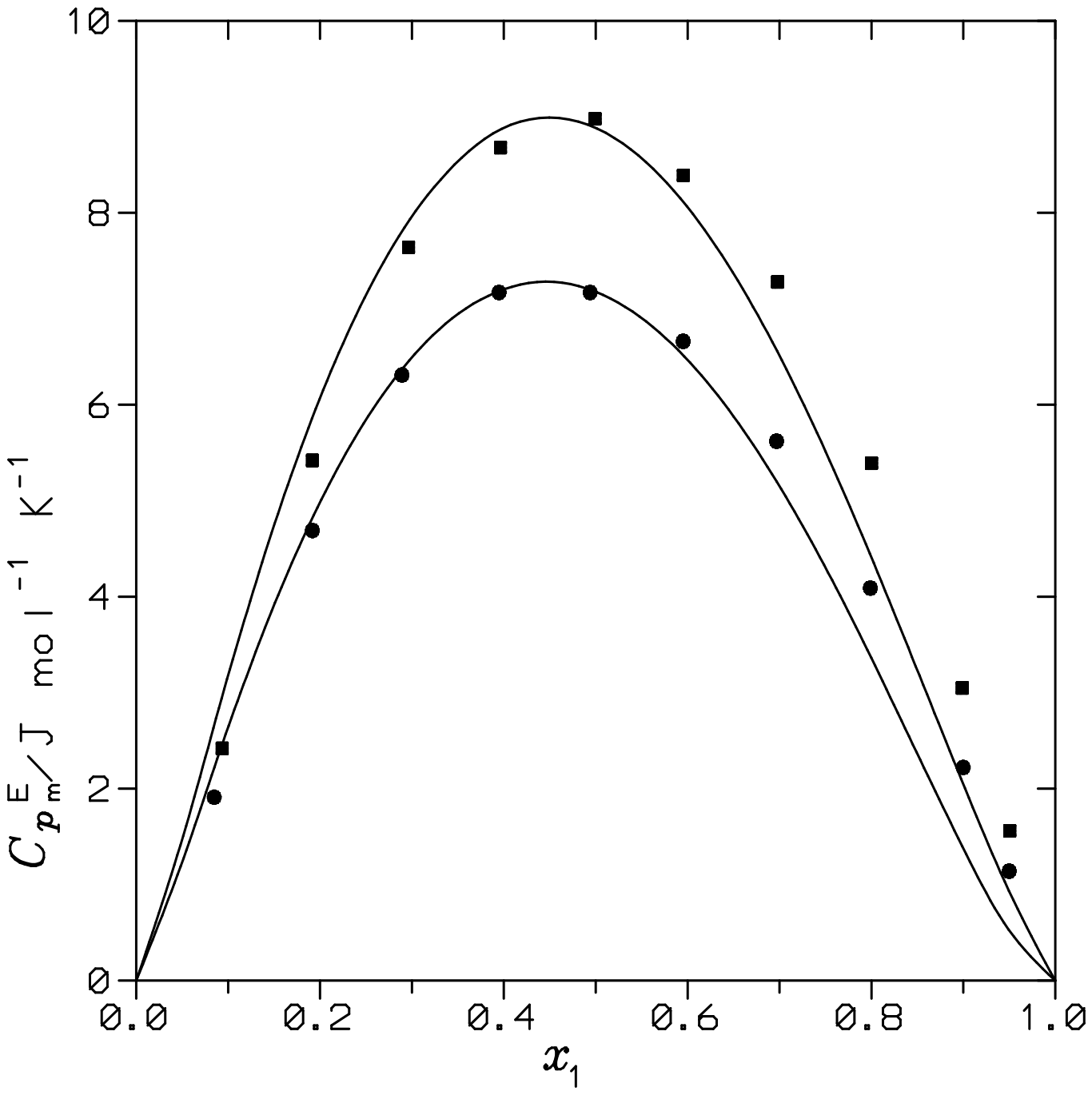

**Figure 6**. $C_{pm}^{\mathrm{E}}$ at 298.15 K and atmospheric pressure for 1-alkanol (1) + methyl methacrylate (2) mixtures. Points, experimental results [78]: (●), methanol; (■), ethanol. Solid lines, DISQUAC calculations with interchange coefficients listed in Table 2.

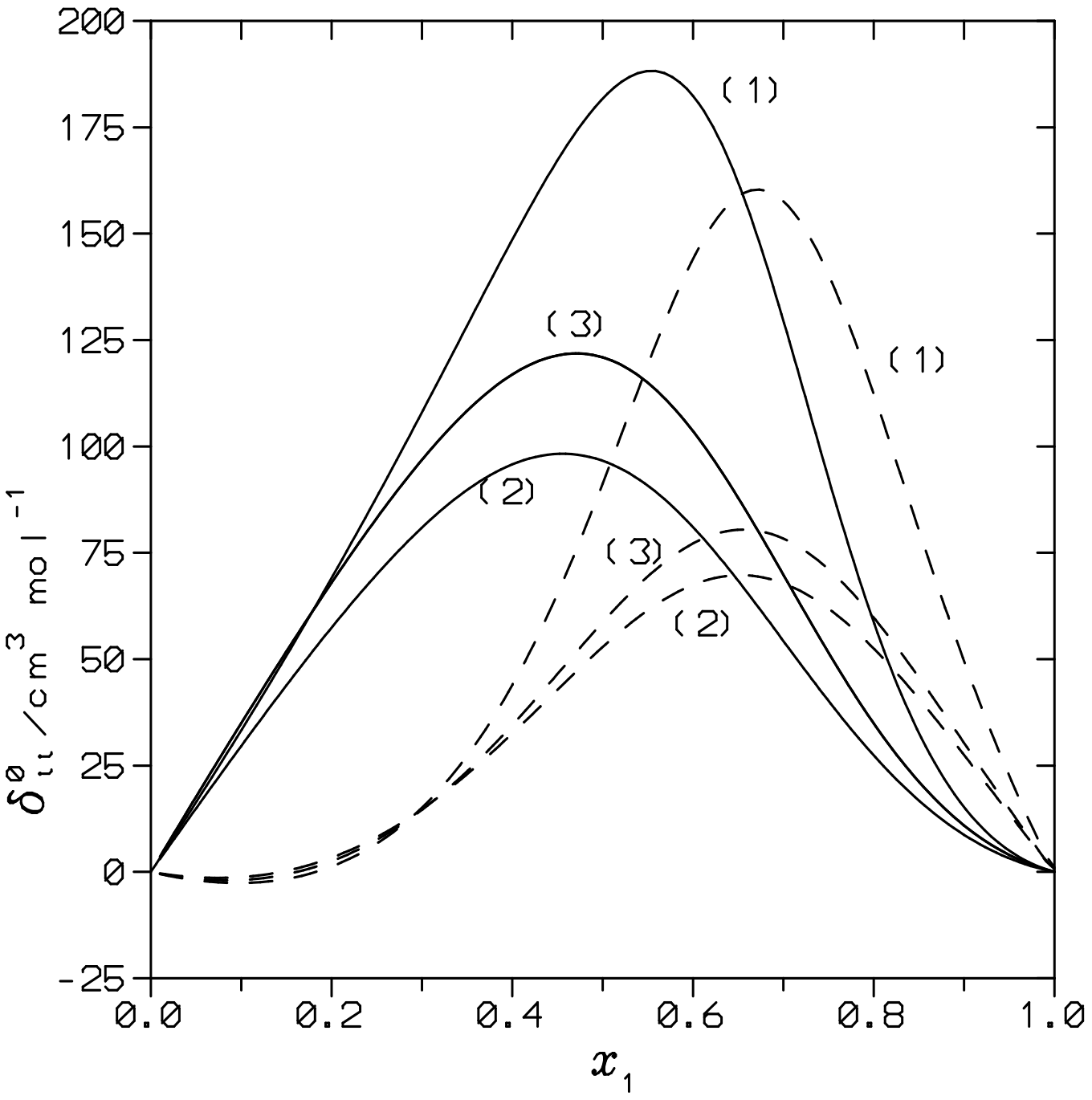

**Figure 7**. $\delta_{ii}^{0}$ at 298.15 K and atmospheric pressure for ester (1) + heptane (2) mixtures. Solid lines, results for $\delta_{11}^{0}$; dashed lines, results for $\delta_{22}^{0}$. Labels: (1), methyl acrylate; (2), methyl methacrylate; (3) methyl propanoate. Calculations are performed using DISQUAC with interchange coefficients listed in Table 2 or from the literature [48].

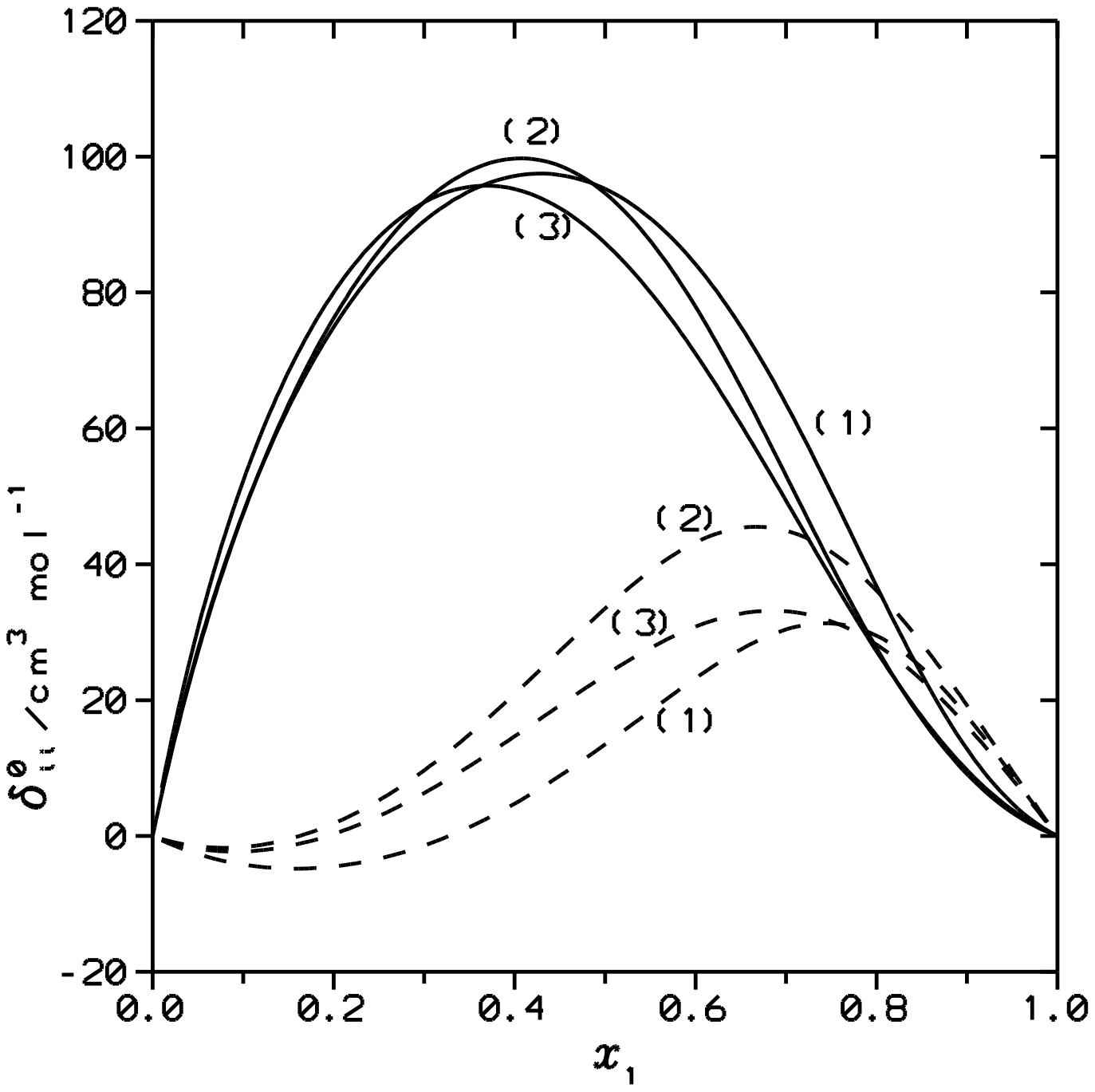

**Figure 8**. $\delta_{ii}^{0}$ at 298.15 K and atmospheric pressure for 1-alkanol (1) + ester (2) mixtures. Solid lines, results for $\delta_{11}^{0}$; dashed lines, results for $\delta_{22}^{0}$. Labels: (1), methanol (1) + methyl methacrylate (2); (2), ethanol (1) + methyl methacrylate (2); (3) ethanol (1) + methyl butanoate (2). Calculations are performed using DISQUAC with interchange coefficients listed in Table 2 or from the literature [24,48].

# 5. Discussion

Below, values of the thermodynamic properties are given at equimolar composition and 298.15 K. On the other hand, $u$ is the number of ($CH_2$) groups in the alkyl chain of acrylates ($H_2C=CH-O=CO-(CH_2)_uCH_3$) or methacrylates ($H_2C=C(CH)_3-O=CO-(CH_2)_uCH_3$); $n$ stands for the number of C atoms in the *n*-alkane.

## 5.1. Systems with alkanes

The values of $H_{\mathrm{m}}^{\mathrm{E}}$ and $\delta_{\mathrm{ii}}^{0}$ for these mixtures are positive (Tables 4 and 6, Figures 1-3 and 7), which indicates that interactions between like molecules are dominant. In addition, the systems methyl acrylate + hexane [49], or methyl methacrylate + cyclohexane [50] show positive azeotropes, i.e., the solutions are characterized by positive deviations from the Raoult’s law. Systems with a given *n*-alkane show decreasing values of $H_{\mathrm{m}}^{\mathrm{E}}$ when $u$ increases (Table 4), a common behavior of ester + *n*-alkane mixtures [18,22]. For example, in the case of solutions including an alkyl acrylate, $H_{\mathrm{m}}^{\mathrm{E}}$ (heptane)/J $mol^{-1}$ [51] = 1740 ($u = 0$) > 1336 ($u = 1$); and for alkyl methacrylate mixtures, $H_{\mathrm{m}}^{\mathrm{E}}$ (hexane) J $mol^{-1}$ = 1137 ($u = 0$) [52] > 660 ($u = 3$; $T$ = 293 K) [53]. The same trend is observed for the values of $H_{\mathrm{m1}}^{\mathrm{E},\infty}$, the partial excess molar enthalpy at infinite dilution of the ester. For mixtures with alkyl acrylates, we have $H_{\mathrm{m1}}^{\mathrm{E},\infty}$(heptane)/kJ $mol^{-1}$ = 7.4 ($u = 0$); 6.2 ($u = 1$) [51]; and for systems with alkyl methacrylates, $H_{\mathrm{m1}}^{\mathrm{E},\infty}$(hexane)/kJ $mol^{-1}$ = 5.4 ($u = 0$) [52], 2.1 ($u = 3$, $T$ = 293 K) [53]. This set of results suggests that, in solutions with a given *n*-alkane, alkanoate-alkanoate interactions become weaker when $u$ increases. In order to investigate this point more carefully, we have examined, as in other applications [18,30], the impact of polarity on bulk properties using the effective dipole moment, $\bar{\mu}_{\mathrm{i}}$, [54,55]. This magnitude can be determined from the equation [30]:

$$\bar{\mu}_{\mathrm{i}} = \left[\frac{\mu_{\mathrm{i}}^{2} N_{\mathrm{A}}}{4\pi\varepsilon_0 V_{\mathrm{mi}} k_{\mathrm{B}} T}\right]^{1/2} \tag{17}$$

where all the symbols have the usual meaning. For acrylic esters, the values of the dipole moments, ($\mu_{\mathrm{i}}$/D), are [56]: 1.76 (methyl acrylate); 1.73 (ethyl acrylate); 1.72 (butyl acrylate); 1.67 (methyl methacrylate); 1.84 (butyl methacrylate), and, in the same order, $\bar{\mu}_{\mathrm{i}}$= 0.703, 0.633, 0.550 and 0.620; 0.557 (Table 3). That is, dipolar interactions between molecules of alkyl acrylate or of alkyl methacrylate become weaker as $u$ increases. We have also evaluated dispersive interactions by means of the mean polarizabilities ($\alpha_{\mathrm{i}}$). The mean polarizability of a molecule can be estimated from the equation [57,58]:

$$\alpha_{\mathrm{i}} = \frac{3\varepsilon_0 V_{\mathrm{mi}}}{N_{\mathrm{A}}} \frac{n_{\mathrm{Di}}^{2} - 1}{n_{\mathrm{Di}}^{2} + 2} \tag{18}$$

where $n_{\mathrm{Di}}$ is the refractive index of the compound. Results (Table 3) show that the values of $\alpha_{\mathrm{i}}$ increase, and consequently dispersive interactions, with $u$ (e.g., $\alpha_{\mathrm{i}}/10^{-24}$ $cm^3$ = 10.5 (methyl methacrylate); 16.1 (butyl methacrylate). The decrease of $H_{\mathrm{m}}^{\mathrm{E}}$ along a homologous series with a given *n*-alkane when $u$ increases may be attributed then to a dominant weakening of dipolar interactions, an effect progressively more important when the ester size increases because the COO group becomes more sterically hindered [59]. This effect is crucial to explain the different ($H_{\mathrm{m}}^{\mathrm{E}}$/J $mol^{-1}$) values of heptane systems with ethyl acrylate (1336 [51]), or methyl methacrylate (1206 [52]) since these isomeric esters have close values of $\bar{\mu}_\mathrm{i}$ and $\alpha_\mathrm{i}$ (Table 3).

The values of $V_\mathrm{m}^\mathrm{E}$ are large and positive (Table S1). Thus, $V_\mathrm{m}^\mathrm{E}$(heptane)/$\mathrm{cm^3 mol^{-1}}$ = 0.888 (methyl acrylate) [60]; 0.768 (methyl methacrylate) [52,61]. That is, the excess functions $V_\mathrm{m}^\mathrm{E}$ and $H_\mathrm{m}^\mathrm{E}$ are of the same sign and one can conclude that the former is mainly determined by the disruption of interactions between like molecules, i.e., by interactional effects. In agreement with this fact, the $\left(\frac{\Delta V_\mathrm{m}^\mathrm{E}}{\Delta T}\right)_p$ values are positive (e.g., 2.5 $10^{-3}$ $\mathrm{cm^3 mol^{-1} K^{-1}}$ for the system methyl acrylate + heptane [60]. In addition, the values of $V_\mathrm{m}^\mathrm{E}$ and $H_\mathrm{m}^\mathrm{E}$ of mixtures with a given acrylic ester increase with $n$ [51,60,61], which reinforces that $V_\mathrm{m}^\mathrm{E}$ is mainly determined by interactional effects.

Next, we consider the situation of the systems within the $G_\mathrm{m}^\mathrm{E}$ vs $H_\mathrm{m}^\mathrm{E}$ diagram [62,63]. Using $G_\mathrm{m}^\mathrm{E}$ values determined from DISQUAC, and experimental results on $H_\mathrm{m}^\mathrm{E}$ from the literature [51,52,64], $G_\mathrm{m}^\mathrm{E}/H_\mathrm{m}^\mathrm{E}$ (heptane) = 894/1740 = 0.51 (methyl acrylate); 678/1206 = 0.56 (methyl methacrylate), and for methyl methacrylate + cyclohexane, $G_\mathrm{m}^\mathrm{E}/H_\mathrm{m}^\mathrm{E}$ = 632/1228 = 0.51. It is well known that systems where dispersive interactions are dominant are commonly situated between the lines $G_\mathrm{m}^\mathrm{E} = (1/3)H_\mathrm{m}^\mathrm{E}$ and $G_\mathrm{m}^\mathrm{E} = (1/2)H_\mathrm{m}^\mathrm{E}$ of the diagram, while those characterized by dipolar interactions are placed between the lines $G_\mathrm{m}^\mathrm{E} = H_\mathrm{m}^\mathrm{E}/2$ and $G_\mathrm{m}^\mathrm{E} = H_\mathrm{m}^\mathrm{E}$. In view of the $G_\mathrm{m}^\mathrm{E}/H_\mathrm{m}^\mathrm{E}$ values given above, one can assume that interactions are mainly dispersive. Note that the values of $TS_\mathrm{m}^\mathrm{E} = H_\mathrm{m}^\mathrm{E} - G_\mathrm{m}^\mathrm{E}$ are large and positive, e.g., 528 J $\mathrm{mol^{-1}}$ for the methyl methacrylate + heptane mixture. On the other hand, the Flory model provides good results on $H_\mathrm{m}^\mathrm{E}$ (Table 4), and this means that the random mixing hypothesis is attained in large extent for the investigated solutions.

### *5.1.1. Isochoric excess molar internal energy*

This excess function has been determined from the equation: [54]:

$$U_{V\mathrm{m}}^\mathrm{E} = H_\mathrm{m}^\mathrm{E} - T\frac{\alpha_p}{\kappa_T}V_\mathrm{m}^\mathrm{E} \tag{19}$$

where $\alpha_p$ is the isobaric thermal expansion coefficient of the mixture. The $T\frac{\alpha_p}{\kappa_T}V_\mathrm{m}^\mathrm{E}$ is the contribution from the equation of state (eos) term to $H_\mathrm{m}^\mathrm{E}$. When data on the $\alpha_p$ and $\kappa_T$ are not available, the corresponding values can be estimated assuming that the system behaves ideally with regards to these properties (see above). Results on $U_{V\mathrm{m}}^\mathrm{E}$ are collected in Table 7 (Figure S3). We remark the large contribution to $H_\mathrm{m}^\mathrm{E}$ from the eos term for a number of systems, e.g., methyl acrylate + heptane, or methyl methacrylate + cyclohexane. However, the more important result is the different variations of $H_\mathrm{m}^\mathrm{E}(n)$ and $U_{V\mathrm{m}}^\mathrm{E}(n)$ for methyl methacrylate systems (Figure 9). Note that $U_{V\mathrm{m}}^\mathrm{E}(n)$ is nearly constant for $n$ = 6,7 and then increases. This suggests the existence of cyclic species in the solutions. In previous investigations on systems involving cyclic molecules (benzene, cyclohexane, $\mathrm{C_6H_5X}$ (X = Cl,Br,I), bicyclic compound, 1-chloro or 1-iodonaphthalene) [65-67], we have shown that $U_{V\mathrm{m}}^\mathrm{E}$ is the result of two contributions. The first one arises from the poorer ability of longer *n*-alkanes to disrupt interactions between the mentioned cyclic molecules and leads to decreased $U_{V\mathrm{m}}^\mathrm{E}$ values. The second contribution arises from the breaking of the correlations of molecular orientations, a local order typical of longer *n*-alkanes and leads to increased values of $U_{Vm}^{E}$. For methyl methacrylate + hexane, or + heptane systems, the two contributions seem to be counterbalanced, while the second one dominates from $n \geq 10$ (Figure 9). In an earlier investigation on *n*-alkanoate + *n*-alkane systems [22], we showed the existence of folded species of the polar compound in mixtures with $CH_3(CH_2)_uCOOCH_3$ ($u \geq 3$) (Figure 9). Here, the existence of cyclic species might be due to the aggregation of the ester, favored by its double bond [68]. A similar behavior could be expected for methyl acrylate systems in view of the close values of $U_{Vm}^{E}$ for the solutions with $n$ = 5,7 (Table 7). This needs further experimental confirmation.

**Table 7**. Molar excess functions, enthalpies ($H_m^E$), volumes ($V_m^E$) and isochoric internal energies ($U_{Vm}^{E}$), at 298.15, atmospheric pressure and equimolar composition for ester (1) + *n*-alkane mixtures and for 1-alkanol (1) + ester (2) systems**.** Values of the excess molar properties at infinite dilution of the first compound ($H_{m1}^{E,\infty}$ and $U_{Vm1}^{E,\infty}$) are also given.

| System | $H_{m1}^{E,\infty}$/ J mol$^{-1}$ | $V_m^E$/ cm$^3$mol$^{-1}$ | $U_{Vm}^{E}$/ J mol$^{-1}$ | $H_{m1}^{E,\infty}$/ kJ mol$^{-1}$ | $U_{Vm1}^{E,\infty}$/ kJ mol$^{-1}$ |
| --- | --- | --- | --- | --- | --- |
| methyl acrylate + $n$-$C_5$ | 1484 [51] | 0.186 [60] | 1444 | | |
| methyl acrylate + $n$-$C_7$ | 1740 [51] | 0.889 [60] | 1478 | 7.4 [51] | 4.2 |
| methyl methacrylate + $n$-$C_5$ | 1253 [61] | 0.281 [61] | 1179 | | |
| methyl methacrylate + $n$-$C_6$ | 1137 [52] | 0.575 [52] | 980 | | |
| methyl methacrylate + $n$-$C_7$ | 1206 [52] | 0.768 [52] | 981 | 5.4 [51] | 4.4 |
| methyl methacrylate + $n$-$C_{10}$ | 1480 [61] | 0.881 [61] | 1206 | | |
| methyl methacrylate + $n$-$C_{12}$ | 1579 [61] | 0.999 [61] | 1262 | | |
| methyl methacrylate + $C_6H_{12}$ | 1228 [64] | 1.103 [64] | 848 | | |
| methanol + methyl methacrylate | 969 [78] | −0.065 [78] | 983 | | |
| ethanol + methyl methacrylate | 1196 [78] | 0.073 [78] | 1194 | | |
| methyl propanoate + $n$-$C_7$ | 1424 [69] | 0.974 [108] | 1141 [18] | 5.4 [69] | 4.3 [18] |
| methyl butanoate + $n$-$C_7$ | 1170 [69] | 0.723 [108] | 960 [18] | 5.0 [69] | 4.0 [18] |

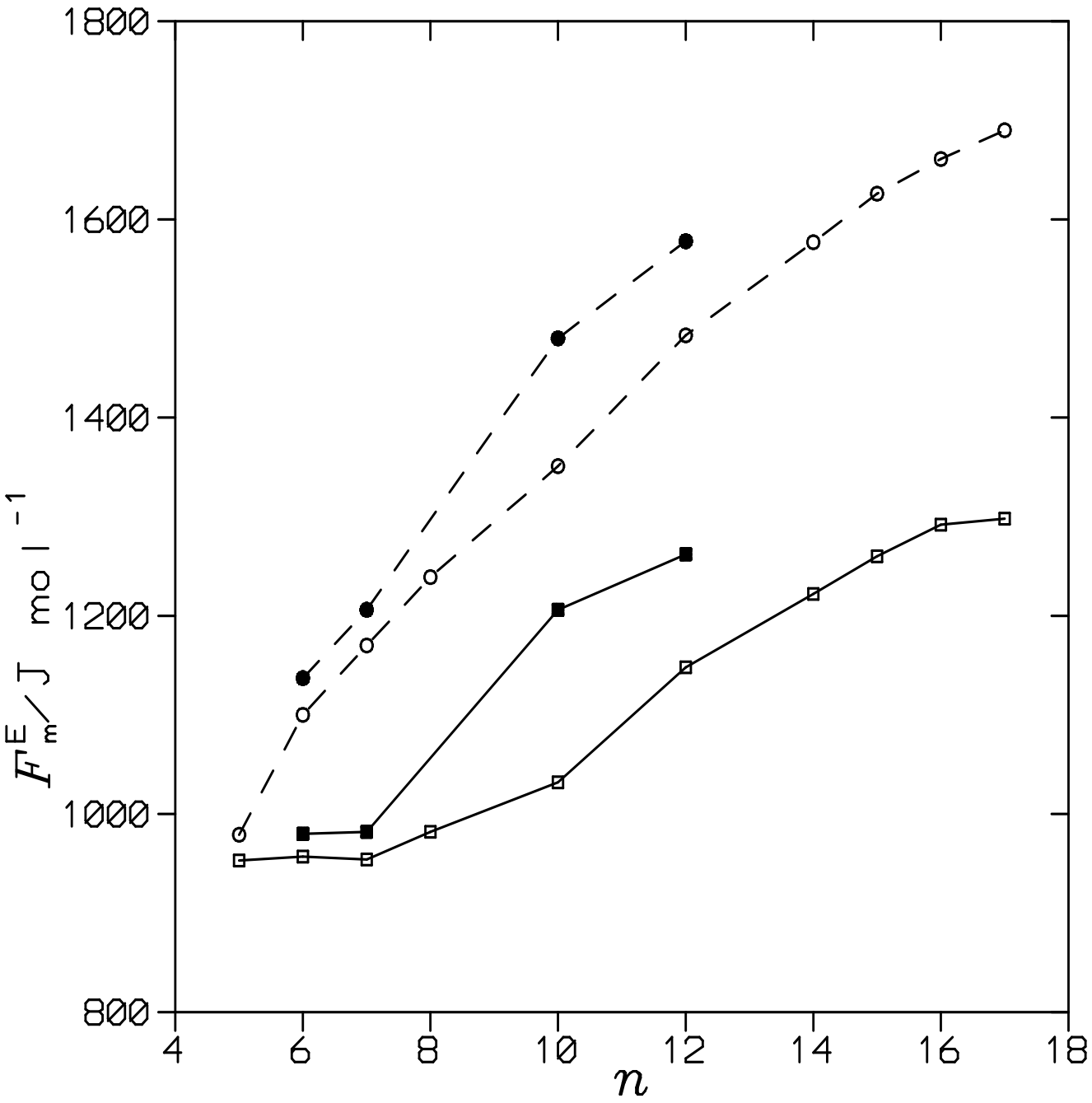

**Figure 9**. Molar excess functions, $F_m^E$, for ester (1) + *n*-alkane (2) mixtures at equimolar composition, 298.15 K and atmospheric pressure vs. $n$, the number of C atoms in the *n*-alkane. Full symbols, systems with methyl methacrylate (this work, [52,61]: (●), $H_m^E$, (■),$U_{Vm}^{E}$. Open symbols, systems with methyl butanoate: [22] (o), $H_m^E$; (□),$U_{Vm}^{E}$. Lines are for the aid of the eye.

### *5.1.2. Comparison with n-alkanaote mixtures*

For this comparison, we have considered systems with methyl, ethyl or butyl propanoate, or with methyl butanoate which are isomeric molecules of $H_2C{=}CH\text{-}O{=}CO\text{-}(CH_2)_uCH_3$ ($u$ = 0,1,3) or methyl methacrylate. Firstly, we note that the $\bar{\mu}_{\mathrm{i}}$ values of methyl propanoate (0.661), ethyl propanoate (0.591), butyl propanoate (0.565), or methyl butanoate (0.615) [18] are close to those of the studied acrylates, which suggests that the dipolar interactions are very similar in systems with *n*-alkanoates or isomeric acrylates. The same occurs for dispersive interactions, since the mean polarizabilities are the same for isomeric esters. Thus, for methyl acrylate or methyl propanoate, $\alpha_{\mathrm{i}}/10^{-24}\ \mathrm{cm}^3 = 8.8$, and for butyl acrylate or butyl propanoate, $\alpha_{\mathrm{i}}/10^{-24}\ \mathrm{cm}^3 = 14.3$ (Table S2). In addition, the application of the Flory model indicates that no meaningful differences exist between orientational effects in the mentioned solutions, as it is demonstrated by their similar values of the mean relative standard deviations of $H_{\mathrm{m}}^{\mathrm{E}}$ ($\bar{\sigma}_{\mathrm{r}}(H_{\mathrm{m}}^{\mathrm{E}})$). Values of $\bar{\sigma}_r(H_m^E)$ have been determined from the expression:

$$\bar{\sigma}_{\mathrm{r}}(H_{\mathrm{m}}^{\mathrm{E}}) = (1/N_S) \sum \sigma_{\mathrm{r}}(H_{\mathrm{m}}^{\mathrm{E}}) \tag{20}$$

where $N_{\mathrm{S}}$ is the number of systems and $\sigma_{\mathrm{r}}(H_{\mathrm{m}}^{\mathrm{E}})$ is the relative standard deviation for $H_{\mathrm{m}}^{\mathrm{E}}$ (calculated replacing $P$ by $H_{\mathrm{m}}^{\mathrm{E}}$ in equation (16)). Thus, $\bar{\sigma}_{\mathrm{r}}(H_{\mathrm{m}}^{\mathrm{E}}) = 0.076$ (methyl propanoate; $N_{\mathrm{S}} = 6$); 0.062 (ethyl propanoate; $N_{\mathrm{S}} = 5$); 0.059 (methyl butanoate; $N_{\mathrm{S}} = 6$) [18]; 0.069 (methyl acrylate; $N_{\mathrm{S}} = 5$); 0.074 (ethyl acrylate; $N_{\mathrm{S}} = 5$); 0.087 (methyl methacrylate; $N_{\mathrm{S}} = 7$). On the other hand, we note that the values of $H_{\mathrm{m}}^{\mathrm{E}}$, $U_{V\mathrm{m}}^{\mathrm{E}}$, $H_{\mathrm{m}1}^{\mathrm{E},\infty}$ and $U_{V\mathrm{m}1}^{\mathrm{E},\infty}$ are quite similar for the methyl methacrylate or methyl butanoate + heptane systems (Table 7), which is consistent with the results mentioned above. As a consequence, one can conclude that the steric effects exerted on the COO group by the remainder parts of the molecule are more or less the same in both esters. For mixtures with alkyl propanoates, $H_{\mathrm{m}}^{\mathrm{E}}$ (heptane)/J $\mathrm{mol}^{-1}$ = 1424 (methyl propanoate) [69] > 1127 (ethyl propanoate) [70] > 758 (butyl propanoate) [71]. Such results are lower than those of the systems with isomeric acrylates (see above). We pay special attention to heptane systems with methyl acrylate or methyl propanoate: $U_{V\mathrm{m}}^{\mathrm{E}}/\mathrm{J\ mol}^{-1}$ = 1478 (methyl acrylate); 1141 (methyl propanoate) [18], and, in the same order, $U_{V\mathrm{m}1}^{\mathrm{E},\infty}/\mathrm{J\ mol}^{-1}$ = 6.2 and 4.3 [18]. It is clear that interactions between acrylate molecules are stronger. In addition, the $\delta_{11}^{0}$ values are also higher for the methyl acrylate system (Figure 7) and the number of molecules of acrylate around a molecule of the same kind is also higher, indicating a larger aggregation of this ester. In contrast, results on $\delta_{11}^{0}$ for methyl methacrylate or butanoate + heptane mixtures are quite similar (Table 6). We remark that, according to $U_{V\mathrm{m}}^{\mathrm{E}}$ data, cyclic species may exist in the system with the acrylate (see above), and that the butanoate may adopt quasi-cyclic structures [22, 72-74] (Figure 9).

## 5.2. 1-Alkanol + methyl methacrylate

Mixtures with methanol, ethanol or 1-propanol are characterized by positive azeotropes, and, therefore, also show positive deviations from the Raoult’s law [75-77]. The corresponding ($H_{\mathrm{m}}^{\mathrm{E}}/\mathrm{J\ mol}^{-1}$) values are positive: 969 (methanol); 1196 (ethanol) [78], and interactions between like molecules are still dominant. These $H_{\mathrm{m}}^{\mathrm{E}}$ data are lower, but not very different, from those of methyl methacrylate + hexane, or + heptane systems, which means that the breaking of interactions between like molecules are partially compensated by the creation of alcohol-ester interactions during the mixing process. Next, we evaluate these enthalpies (termed as $\Delta H_{\text{OH-COO}}^{\text{int}}$). If structural effects are neglected [54,79], they can be evaluated from the expression [80,81]:

$$
\begin{aligned}
\Delta H_{\text{OH-COO}}^{\text{int}} = {} & H_{\text{m1}}^{\text{E},\infty}(\text{1-alkanol + alkanoate}) \\
& - H_{\text{m1}}^{\text{E},\infty}(\text{1-alkanol + heptane}) - H_{\text{m1}}^{\text{E},\infty}(\text{alkanoate + heptane})
\end{aligned}
\tag{21}
$$

where $H_{\text{m1}}^{\text{E},\infty}$ stands for the partial excess molar enthalpy at infinite dilution of the first component in the corresponding binary mixture. As in previous applications [80,82,83], the value of $H_{\text{m1}}^{\text{E},\infty}$ (1-alkanol + heptane) is taken equal to $H_{\text{m1}}^{\text{E},\infty}$ = 23.2 kJ mol$^{-1}$ [84,85] and is considered independent of the alkanol. Using $H_{\text{m1}}^{\text{E},\infty}$/kJ mol$^{-1}$ = 5.4 (methyl methacrylate + heptane [52]); 6.3 (methanol + methyl methacrylate); 7.7 (ethanol + methyl methacrylate) [78], we have $\Delta H_{\text{OH-COO}}^{\text{int}}$/kJ mol$^{-1}$ = −22.3 (methanol); −20.9 (ethanol). These results suggest that the $\Delta H_{\text{OH-COO}}^{\text{int}}$ value is, in practice, independent of the alcohol, and that the different values of $H_{\text{m1}}^{\text{E},\infty}$ for the solutions with methanol or ethanol are more related to increasing steric effects of the OH group when the alcohol size increases, which leads to a lower number of interactions between unlike molecules created upon mixing, than to different $\Delta H_{\text{OH-COO}}^{\text{int}}$ values.

Structural effects contribute largely to the values of $V_{\text{m}}^{\text{E}}$ for systems involving methanol or ethanol. In fact, $V_{\text{m}}^{\text{E}}$ is slightly negative for the methanol solution (−0.065 cm$^3$mol$^{-1}$) and slightly positive for the system with ethanol (0.073 cm$^3$mol$^{-1}$) [78]. As a consequence, values of $U_{V\text{m}}^{\text{E}}$ and $H_{\text{m}}^{\text{E}}$ are quite similar (Table 7). Mixtures with longer 1-alkanols show increased $V_{\text{m}}^{\text{E}}$ values due to a larger positive interactional contribution to this property. In the case of the 1-pentanol system, $V_{\text{m}}^{\text{E}}$ = 0.618 cm$^3$mol$^{-1}$ [86].

The ($C_{p\text{m}}^{\text{E}}$/J mol$^{-1}$K$^{-1}$) values are positive (7.2 (methanol); 8.9 (ethanol) [78]), and lower than those for 1-alkanol + *n*-alkane mixtures (11.7 J mol$^{-1}$K$^{-1}$ for the ethanol + heptane solution [87]). This indicates that association effects are weaker than in 1-alkanol + alkane systems. The position of the solutions in the $G_{\text{m}}^{\text{E}}$ vs $H_{\text{m}}^{\text{E}}$ diagram confirms this statement. DISQUAC predicts for the methanol or ethanol + methyl methacrylate mixtures, $G_{\text{m}}^{\text{E}}$/J mol$^{-1}$= 816 and 825, respectively, and therefore in the same order, $G_{\text{m}}^{\text{E}}/H_{\text{m}}^{\text{E}}$= 0.84; 0.69. That is, the mixtures are situated between the lines $G_{\text{m}}^{\text{E}} = (1/2)H_{\text{m}}^{\text{E}}$ and $G_{\text{m}}^{\text{E}} = H_{\text{m}}^{\text{E}}$ of the diagram, the region where systems characterized by dipolar interactions are encountered. We underline that mixtures where self-association effects are dominant are placed well above the line $G_{\text{m}}^{\text{E}} = H_{\text{m}}^{\text{E}}$. Accordingly, the results obtained from the Flory model are much poorer (Table 4). The fact that dipolar interactions are dominant in this kind of solutions is supported by positive values of ($TS_{\text{m}}^{\text{E}}$/J mol$^{-1}$): 153 (methanol) and 388 (ethanol). Compare such results with those for the mixtures methyl methacrylate + heptane (528 J mol$^{-1}$, see above) and ethanol + hexane ($TS_{\text{m}}^{\text{E}}$/J mol$^{-1}$ = $H_{\text{m}}^{\text{E}}$ (=557) [88] − $G_{\text{m}}^{\text{E}}$ (=1388) [89] = −831).

Association effects lead to large positive values of $\delta_{11}^{0}$ (1560 cm$^3$mol$^{-1}$ for the ethanol + heptane mixture [90]). The corresponding results for the 1-alkanol + methyl methacrylate systems are much lower (94.6 cm$^3$ mol$^{-1}$ for the ethanol solution). This large decrease of the $\delta_{11}^{0}$ value indicates that the acrylate is a good breaker of the alcohol network. On the other hand, since $\delta_{\text{ii}}^{0} > 0$ and $\delta_{\text{ij}}^{0} < 0$, one can conclude that interactions between like molecules are dominant. Inspection of Figure 8 shows that methanol or ethanol + methyl methacrylate systems differ essentially by the $\delta_{22}^{0}$ values. Since $\delta_{22}^{0}$ (ethanol) > $\delta_{22}^{0}$ (methanol), it suggests that the number of alkanol molecules around a central molecule of acrylate is larger when methanol is involved. It is to be noted that for the ethanol + methyl butanoate mixture, the $\delta_{\mathrm{ii}}^{0}$ results are rather close to those of the mixture with methyl methacrylate (Figure 8), which fits well with the fact that the steric effects exerted on the COO group is similar in both esters (see above). In agreement with this fact, the value of $\Delta H_{\text{OH-COO}}^{\text{int}}/\text{kJ mol}^{-1} = -22.5$, a result obtained using $H_{\mathrm{m1}}^{\mathrm{E},\infty}/\text{kJ mol}^{-1} = 5.0$ (methyl butanoate + heptane) [69] and 5.66 (ethanol + methyl butanoate) [91], and not far from that of the ethanol + methyl methacrylate system (see above).

## 5.3. DISQUAC results and comparison with UNIFAC

Firstly, we note that the interchange coefficients $C_{\mathrm{sk,l}}^{\mathrm{QUAC}}$ (s = a, h; l =1,2,3) are independent of the acrylate (s = a) in systems with *n*-alkanes or of the 1-alkanol (s = h) considered in mixtures with methyl methacrylate (Table 2). Similar trends have been encountered for other systems previously investigated [92-94]. In addition, the same interaction parameters, both DIS and QUAC, can be used for alcoholic solutions involving other acrylic esters. Thus, the model provides fairly good results for the coordinates of the azeotropes for alkanol systems with methyl or ethyl acrylate (Table 5).

DISQUAC improves UNIFAC results on $H_{\mathrm{m}}^{\mathrm{E}}$ for systems with shorter *n*-alkanes and methyl or ethyl acrylate (Table 4). For the methyl methacrylate + hexane system at 333.15 K, UNIFAC gives $\sigma_{\mathrm{r}}(P) = 0.013$, not far from the DISQUAC result (Table 5). DISQUAC provides better results on $H_{\mathrm{m}}^{\mathrm{E}}$ (Table 4) and VLE (Table 5) for the methyl methacrylate + cyclohexane mixture (Table 5), which shows that the representation of thermodynamic data of mixtures including cyclic molecules is usually more difficult in the framework of UNIFAC. Of particular interest is the comparison of model calculations for the methanol + methyl methacrylate mixture, since in UNIFAC methanol is a main group by itself (No 6). Calculations reveal that both models provide very similar results for $H_{\mathrm{m}}^{\mathrm{E}}$ and VLE (Tables 4 and 5), which is also valid for ethanol mixtures. In view of these results obtained from physical models, one can conclude, in agreement with our previous findings, that association/solvation effects are of minor importance. Finally, we remark that DISQUAC represents much better $C_{p\mathrm{m}}^{\mathrm{E}}$ data. In fact, UNIFAC yields $C_{p\mathrm{m}}^{\mathrm{E}}$ (methyl methacrylate)/$\text{J mol}^{-1}\text{K}^{-1}$ = 2.4 (methanol); 5.3 (ethanol), far from the experimental values (see above). This indicates that the temperature dependence of the DISQUAC interaction parameters is more appropriate.

# 6. Conclusions

Binary systems formed by acrylic ester and alkane or 1-alkanol have been studied using data on VLE, $H_{\mathrm{m}}^{\mathrm{E}}$, $V_{\mathrm{m}}^{\mathrm{E}}$, $C_{p\mathrm{m}}^{\mathrm{E}}$, or $U_{V\mathrm{m}}^{\mathrm{E}}$ and by means of different models. The experimental data reveal that mixtures with alkanes show weak orientational effects, and that these ones are much stronger in 1-alkanol systems. This is supported by results from the Flory model. In mixtures with a given *n*-alkane, interactions between ester molecules become weaker when their size increases due to the weakening of the corresponding dipolar interactions. The comparison of thermodynamic data for the mixtures methyl acrylate or methyl propanoate + heptane shows that interactions between acrylate molecules are stronger probably due to larger aggregation of the acrylate, as it is demonstrated by the larger $\delta_{11}^{0}$ values encountered for this solution. The thermodynamic data of methyl methacrylate or methyl butanoate + heptane systems are quite similar, and this points to no meaningful difference exists between the steric effects exerted on the COO group in both esters. From the $U_{V\mathrm{m}}^{\mathrm{E}}(n)$ data for methyl methacrylate mixtures, it is possible to conclude that cyclic dimers of the ester may exist. Acrylates are good breakers of the alcohol network and alkanol-ester interactions are practically independent of the alcohol. The different $H_{\mathrm{m}}^{\mathrm{E}}$ values for this type of solutions can be ascribed to steric effects. DISQUAC improves UNIFAC calculations on $H_{\mathrm{m}}^{\mathrm{E}}$ for systems with shorter *n*-alkanes and methyl or ethyl acrylate. Both models give similar results on VLE and $H_{\mathrm{m}}^{\mathrm{E}}$ for 1-alkanol solutions, although the former describes more accurately $C_{p\mathrm{m}}^{\mathrm{E}}$ of these systems.

# Funding

This work was supported by Project PID2022-137104NA-I00 funded by MICIU/AEI/10.13039/501100011033/ and by FEDER, UE, and also by Project VA168P25 funded by Junta de Castilla y León and European Regional Development Fund (FEDER, UE). J. V. Alves-Laurentino would like to acknowledge funding from European Social Fund Plus, Operational Programme of Castilla y León, and from Junta de Castilla y León, through Consejería de Educación.

# List of symbols

| | |
| --- | --- |
| $c_{p\mathrm{st}}$ | heat capacity interaction parameter |
| $C$ | DISQUAC interchange coefficient or heat capacity |
| $\mathrm{dev}(H_{\mathrm{m}}^{\mathrm{E}})$ | relative deviation for $H_{\mathrm{m}}^{\mathrm{E}}$ (equation 15) |
| $g_{\mathrm{st}}$ | Gibbs energy interaction parameter |
| $G$ | Gibbs energy |
| $G_{\mathrm{ij}}$ | Kirkwood-Buff integral |
| $h_{\mathrm{st}}$ | enthalpy interaction parameter |
| $H$ | enthalpy |
| $n$ | number of C atoms in the *n*-alkane |
| $n_{\mathrm{D}}$ | refractive index |
| $N_{\mathrm{A}}$ | Avogadro’s constant |
| $P$ | pressure |
| $u$ | number of $CH_2$ groups in the acrylate |
| $U$ | internal energy |
| $S$ | entropy |
| $T$ | temperature |
| $V$ | volume |

*Superscripts*

| | |
| --- | --- |
| E | excess property |
| * | reduction property in Flory’s model |
| $\infty$ | property at infinite dilution |

*Subscripts*

| | |
| --- | --- |
| (i,j) | component in the mixture (i,j=1,2) |
| m | molar property |
| $p$ | isobaric property |
| $V$ | isochoric property |
| (s,t) | type of surfaces in DISQUAC |

*Greek symbols*

| | |
| --- | --- |
| $\alpha$ | mean polarizability |
| $\alpha_p$ | isobaric thermal expansion coefficient |
| $\kappa_T$ | isothermal compressibility |
| $\mu$ | dipole moment |
| $\bar{\mu}$ | effective dipole moment (equation 17) |
| $\sigma_{\mathrm{r}}(P)$ | relative standard deviation for pressure (equation 16) |

# Thermodynamics of acrylic ester mixtures

## Supplementary material

Juan Antonio González*, Fernando Hevia, Luis Felipe Sanz, Daniel Lozano-Martín, Susana Villa, João Victor Alves-Laurentino

GETEF. Departamento de Física Aplicada. Facultad de Ciencias. Universidad de Valladolid. Paseo de Belén, 7, 47011 Valladolid, Spain.

* Corresponding author, e-mail: jagl@uva.es

# Tables and figures

**Table S1**. Excess molar volumes, $V_{\mathrm{m}}^{\mathrm{E}}$, for acrylic ester (1) + organic solvent (2) mixtures at 298.15 K, atmospheric pressure and equimolar composition. Comparison between experimental results with Flory calculations using interaction parameters listed in Table 4.

| System | $V_{\mathrm{m}}^{\mathrm{E}}/\mathrm{cm^3 mol^{-1}}$ | | Ref. |
| --- | --- | --- | --- |
| | Exp. | Flory | |
| methyl acrylate + $n$-$C_5$ | 0.186 | 1.012 | [S1] |
| methyl acrylate + $n$-$C_7$ | 0.889 | 1.685 | [S1] |
| methyl methacrylate + $n$-$C_5$ | 0.575 | 0.566 | [S2] |
| methyl methacrylate + $n$-$C_7$ | 0.768 | 1.048 | [S3] |
| methyl methacrylate + $n$-$C_{10}$ | 0.811 | 1.491 | [S2] |
| methyl methacrylate + $n$-$C_{12}$ | 0.999 | 1.646 | [S2] |
| methyl methacrylate + $C_6H_{12}$ | 1.103 | 0.984 | [S4] |
| methyl methacrylate + methanol | −0.065 | 0.789 | [S5] |
| methyl methacrylate + ethanol | 0.073 | 1.061 | [S5] |

**Table S2**. Physical constants[a] of *n*-alkanoates at 298.15 K and atmospheric pressure.

| Ester | $V_{\mathrm{mi}}/\mathrm{cm^3 mol^{-1}}$ | $n_{\mathrm{Di}}$ | $\alpha_{\mathrm{i}}/10^{-24}\ \mathrm{cm^3 mol^{-1}}$ |
| --- | --- | --- | --- |
| methyl propanoate | 96.92 [S6] | 1.3745 [S7] | 8.8 |
| ethyl propanoate | 115.48 [S6] | 1.3815 [S8] | 10.6 |
| butyl propanoate | 149.42 [S6] | 1.3989 [S9] | 14.3 |
| methyl butanoate | 114.42 [S6] | 1.3849 [S7] | 10.6 |

[a] $V_{\mathrm{mi}}$, molar volume, $n_{\mathrm{Di}}$, refractive index; $\alpha_{\mathrm{i}}$, mean polarizability.

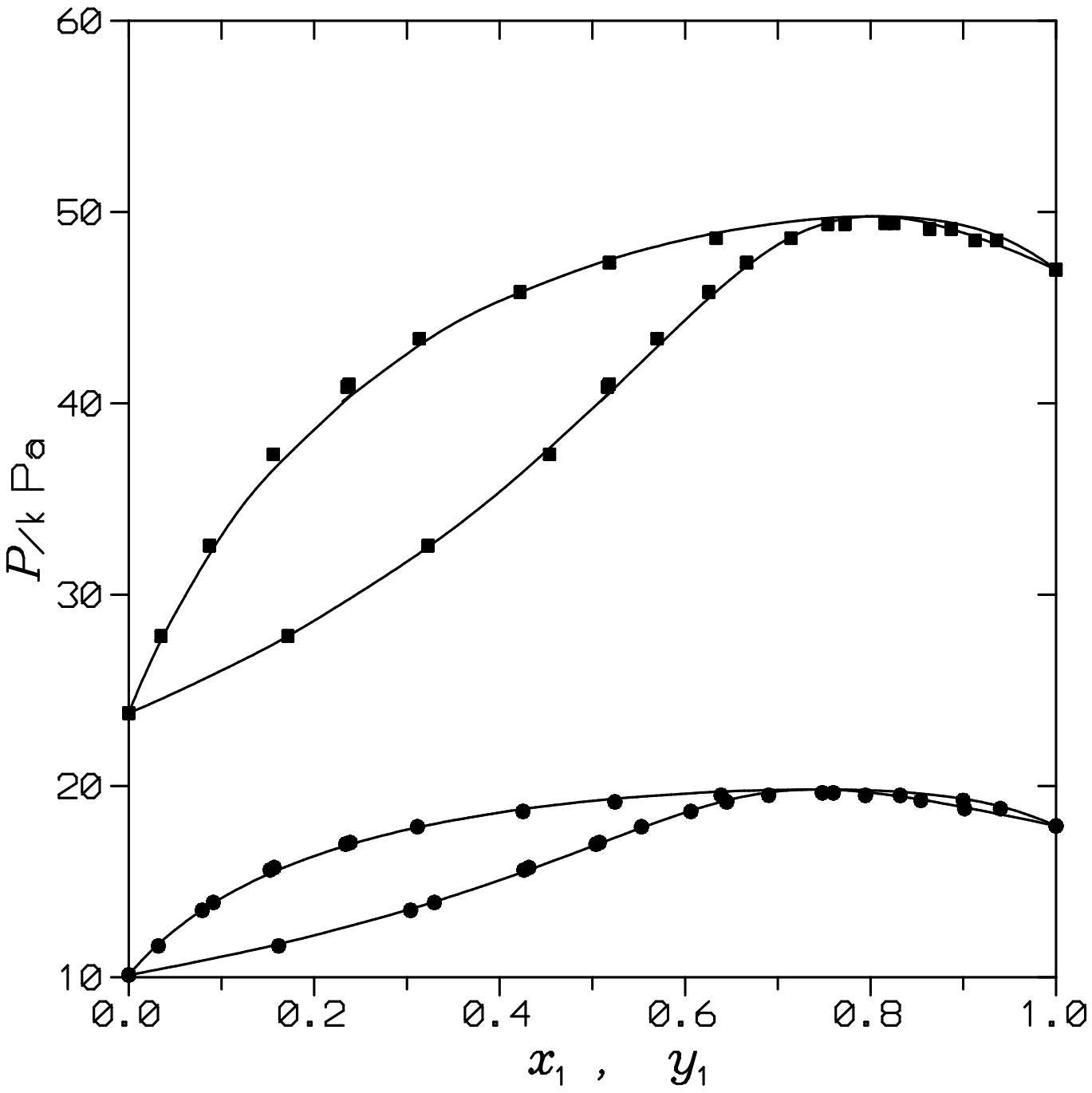

**Figure S1**. VLE for the ethanol (1) + methyl methacrylate (2) system. Points, experimental results [S5]: (●), $T$ = 313.15 K; (■), $T$ = 333.15 K. Solid lines, DISQUAC calculations with interchange coefficients listed in Table 2.

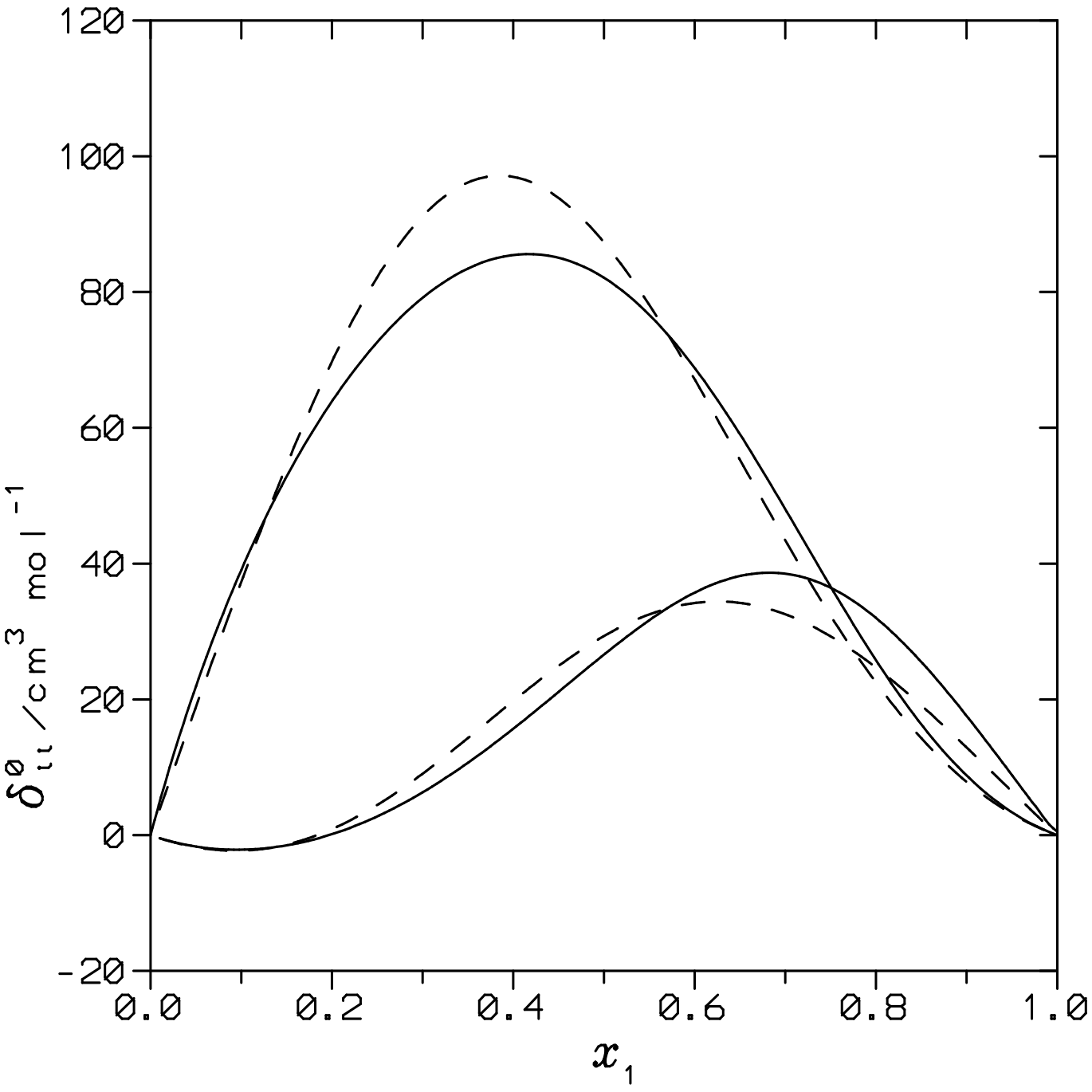

**Figure S2**. $\delta_{ii}^{0}$ at 313.15 K and atmospheric pressure for the ethanol (1) + methyl methacrylate (2) system. Solid lines, DISQUAC calculations using interchange coefficients listed in Table 2, dashed lines experimental results [S5, S10]. Upper curves, $\delta_{11}^{0}$ values; lower curves, $\delta_{22}^{0}$ results.

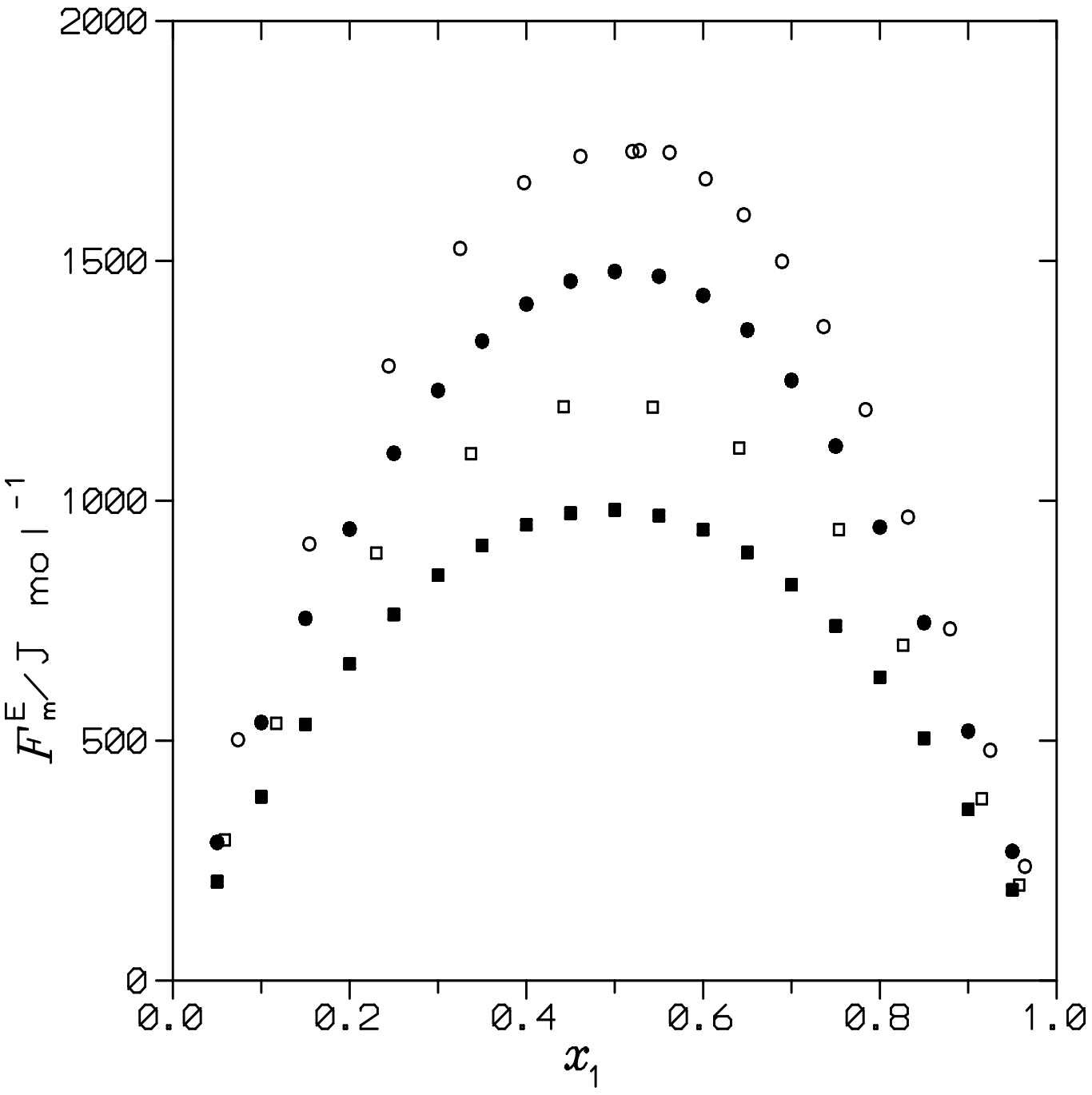

**Figure S3**. Molar excess functions, $F_{\mathrm{m}}^{\mathrm{E}}$, for acrylic ester (1) + heptane (2) mixtures at 298.15 K and atmospheric pressure. Open symbols, $F_{\mathrm{m}}^{\mathrm{E}} = H_{\mathrm{m}}^{\mathrm{E}}$. Full symbols, $F_{\mathrm{m}}^{\mathrm{E}} = U_{V\mathrm{m}}^{\mathrm{E}}$. (o); (●), mixtures with methyl acrylate (this work, [S11]; (□); (■), mixtures with methyl methacrylate ([S3], this work).